\documentclass[11pt,a4paper]{article}
\usepackage{amssymb,amsmath,geometry}
\usepackage{graphicx,xcolor,array,placeins}
\usepackage[sc,small,margin=1cm]{caption}
\usepackage{hyperref}
\hypersetup{
    colorlinks=true,
    linkcolor=black,
    citecolor=black,
    filecolor=black,
    urlcolor=blue,
    pdftitle={Massive Maass-Jacobi forms from SL(3) Eisenstein series},
    pdfauthor={Marcus Berg and Daniel Persson},
}

\newcommand{\be}{\begin{equation}}
\newcommand{\ee}{\end{equation}}

\newcommand{\Z}{\mathbb{Z}}
\newcommand{\R}{\mathbb{R}}

\newcommand{\HH}{\mathbb{H}}
\newcommand{\SL}{\mathrm{SL}}

\newcommand{\SO}{\mathrm{SO}}

\begin{document}
\hypersetup{pageanchor=false}
\begin{center}
\end{center}

\begin{center}

{\LARGE \bf \sc  Massive Maass--Jacobi forms \\[-2mm] from \\[2mm]  $\SL(3)$ Eisenstein series}\\[5mm]

\vspace{6mm}
\normalsize
{\large  Marcus Berg${}^{1,2}$ and Daniel Persson${}^3$}

\vspace{8mm}
${}^{1}${\it Department of Physics\\
Karlstad University, 651 88 Karlstad, Sweden}\\[1mm]
\hspace{-0cm} $^{2}${\it Nordita}\\
{\it Stockholm University and KTH Royal Institute of Technology}\\{\it Hannes Alfv\'ens v\"ag 12, 106 91 Stockholm, Sweden}\\[4mm]
${}^{3}${\it Department of Mathematical Sciences\\
Chalmers University of Technology \\ University of Gothenburg \\ 412 96 Gothenburg, Sweden}

\vspace{10mm}

\hrule

\vspace{5mm}

 \begin{tabular}{p{15cm}}
\noalign{\vskip 5mm}
{\small\bf Abstract}\\[1.5mm]
We show that massive Maass--Jacobi forms arise in the Fourier expansion of a
degenerate $\SL(3)$ lattice Eisenstein series along a maximal parabolic subgroup.
Viewed from the $\SL(2)$ subgroup of the Levi factor, the additional Cartan
modulus becomes the invariant mass parameter, and the oscillatory part of the
expansion is a tower of massive Kronecker--Eisenstein series. Projection onto
primitive elliptic characters recovers the primitive massive Eisenstein series at
every positive value of the mass. Equivalently, this series is the Poincar\'e
series of a single Fourier coefficient of the $\SL(3)$ series, which gives a
precise form to a conjecture made in our earlier work. We also describe the complete
non-abelian Fourier expansion along the Heisenberg group and relate the tower to
the Kronecker limit formula for ternary lattices. Finally, we express the
magnitudes of massless Dirac determinants on a three-torus through the same
lattice Eisenstein series.
\end{tabular}

\vspace{6mm}
\hrule
\end{center}

\thispagestyle{empty}

\newpage
\setcounter{page}{1}
\hypersetup{pageanchor=true}

\setcounter{tocdepth}{2}
\tableofcontents


\bigskip

\newpage

\section{Introduction}

\subsection{Background and motivation}
\label{sec:intro-background}
A quantum field theory on a torus cannot depend on the basis chosen for
the lattice that defines the torus. For a two-torus with modular
parameter $\tau$ this is invariance under $\SL(2,\Z)$, and it is the
reason why modular forms and Jacobi forms appear throughout conformal
field theory and string perturbation theory. For a torus of dimension
$n$ the modular group is replaced by $\SL(n,\Z)$. It acts on the
symmetric space $\SL(n,\R)/\SO(n)$ of flat tori of unit volume with a
chosen lattice basis, and partition functions become automorphic
functions on the quotient. A basic example is the free massless scalar
field: its thermal partition function on
$\R^{d-q}\times T^{q+1}$ is given in terms of an Eisenstein series for
$\SL(q+1,\Z)$ \cite{AlessioBarnichBonte}. Modular properties of
conformal field theories in higher dimensions have also been studied on
$T^2\times\R^{d-1}$ (see e.g.\ \cite{Shaghoulian}) and on $S^{2D-1}\times S^1$
(see e.g.\  \cite{LeiVanLeuven}).

The situation changes when there is a mass scale in the theory. The partition function
is still independent of the lattice basis, but the functions that appear
are of a different kind. The massive dispersion relation replaces powers
by Bessel functions, the mass enters as a continuous parameter, and the
result is no longer an eigenfunction of the invariant Laplacian. Such
functions arise in string theory on plane-wave backgrounds, where the
curvature of spacetime acts as a mass on the worldsheet
\cite{Bergman:2002hv,Takayanagi,Sugawara}. They also describe
two-dimensional field theories close to criticality on a torus, such as
the near-critical Ising model \cite{SaleurItzykson,Berg:2023pca} and
massive free fermions \cite{DowningMurthyWatts}, as well as the thermal
partition functions of massive scalar fields \cite{AggarwalBarnich}.

Bringmann, Gannon and one of us (MB) gave these functions a
mathematical framework \cite{Berg:2019jhh}. A \emph{massive Maass form} is a smooth
family $f_\mu(\tau)$, $\mu>0$, which for each fixed $\mu$ transforms
like a modular form and has polynomial growth at the cusps. The Laplace
eigenvalue equation of an ordinary Maass form is replaced by a
differential equation in which the eigenvalue becomes a differential
operator in the mass, of order at most two. A \emph{massive
Maass--Jacobi form} depends in addition on an elliptic variable $z$ and
transforms like a Jacobi form. It satisfies an equation of the same type
for the Jacobi Laplacian, together with an eigenvalue equation for a
cubic Casimir operator. The precise definitions are recalled in
Section~\ref{massiveprel}.

The example that concerns us here is the \emph{massive Eisenstein
series}. With an elliptic variable $z=\alpha\tau+\beta$ it is
\[
 \mathcal E_{s,\mu}(z;\tau)
 =\frac{\pi^s}{\Gamma(s)}\sum_{\gcd(r,\ell)=1}
 \left(\frac{\sqrt{\mu\tau_2}}{|r\tau+\ell|}\right)^{s}
 K_{s}\left(2\pi\sqrt{\frac{\mu}{\tau_2}}\,|r\tau+\ell|\right)
 e^{2\pi i(r\beta-\ell\alpha)},
\]
where the sum runs over pairs of coprime integers. At $z=0$ this is the
series $\mathcal E_{s,\mu}(\tau)$ studied in \cite{MassiveThetaLifts}.
It is modular invariant for every $\mu>0$, and for $\Re s>1$ it tends
to the non-holomorphic Eisenstein series $E_s(\tau)$ as $\mu\to0^+$.
The latter is an eigenfunction of the hyperbolic Laplacian
$\Delta_{\tau,0}$ with eigenvalue $-s(s-1)$. Its \emph{massive
deformation} satisfies instead
\[
 \Delta_{\tau,0}\,\mathcal E_{s,\mu}(\tau)
 =\left[-\mu^2\partial_\mu^2+2(s-1)\mu\partial_\mu-s(s-1)\right]
       \mathcal E_{s,\mu}(\tau),
\]
so the eigenvalue has become a differential operator in $\mu$. With the
elliptic variable included, the series is a massive Maass--Jacobi form
of weight and index zero (Section~\ref{sec:primitive}). The sum of the
same terms over all pairs $(r,\ell)\ne(0,0)$ is, up to normalization,
the massive Kronecker--Eisenstein series of
\cite[Corollary~3.5]{Berg:2019jhh}. At $s=1$ this is the function into
which the torus amplitudes of the plane-wave string were repackaged in
\cite{Berg:2019jhh}, again up to normalization.

By definition, a massive Maass form is a function on
$\HH\times\R_{>0}$, and the mass is an external parameter on which the
modular group does not act. It is natural to ask whether this larger
space is part of a symmetric space of higher rank, with the mass as one
of its coordinates, and whether massive forms are then pieces of
ordinary (massless) automorphic forms on a larger group. This question
was raised in the outlook of \cite[Section~6]{Berg:2019jhh}. It was
suggested there, in remarks not intended to be rigorous, that massive
forms for $\SL(2)$ should arise from automorphic forms on groups such as
$\SL(3)$ by a procedure analogous to a warped Kaluza--Klein (KK)
reduction. As a first indication, it was observed that the nonzero modes of the $\SL(3)$ Eisenstein series in
\cite[Appendix~A]{Kiritsis:1997em} resemble the lattice sum of
\cite[Proposition~3.3]{Berg:2019jhh}. In
\cite[Section~6]{MassiveThetaLifts} we formulated this expectation as a
conjecture: the massive Eisenstein series should occur as Fourier
coefficients of an automorphic form on $\SL(3,\R)$.

The physical picture behind this suggestion is simple. Consider a free
massless field on a rectangular three-torus with periods
$2\pi R_0,2\pi R_1,2\pi R_2$, and expand it in Fourier modes around the
third circle. The mode $N\ne0$ is a field on the remaining two-torus
with mass $|N|/R_2$. In units of $1/R_1$ this mass is $m_N=|N|R_1/R_2$,
while the two-torus has $\tau_2=R_0/R_1$. The combination that is
invariant under the modular group of the two-torus is
$\mu_N=m_N^2\tau_2$ \cite{Berg:2023pca}, that is
\[
 \mu_N=N^2\,\frac{R_0R_1}{R_2^2}.
\]
Now $R_0R_1/R_2^2$ is a shape modulus of the three-torus. It is
therefore a coordinate on the space of flat three-tori, on which
$\SL(3,\Z)$ acts, and the modular group of the two-torus is an
$\SL(2,\Z)$ subgroup of $\SL(3,\Z)$. In this setting mass dependence
and modular covariance have a common geometric origin.

This picture identifies an invariant mass parameter, but it does not by itself produce a
massive Maass--Jacobi form. For that one has to identify a complete
lattice sum, with its arithmetic weights and its normalization, and
verify the differential equations in the definition of
\cite{Berg:2019jhh}. (Matching the
Bessel function in a single Fourier coefficient is not sufficient,
since a modular transformation relabels the whole two-dimensional
lattice of frequencies.) It is the purpose of the present work to carry
this out for one of the simplest automorphic forms of higher rank, a
degenerate Eisenstein series on $\SL(3)$.

\subsection{Summary of results}
\label{sec:intro-results}
We work with the lattice Eisenstein series
\[
 E^{\min}(g;s)=\sum_{m\in\Z^3\setminus\{0\}}
       \bigl[m(gg^T)^{-1}m^T\bigr]^{-s},\qquad \Re s>\frac32 ,
\]
on $\SL(3,\Z)\backslash\SL(3,\R)/\SO(3)$, continued meromorphically in
$s$. We denote it by $E^{\min}$ since it is attached to the family of
minimal representations of $\SL(3,\R)$ \cite{Pioline:2009qt}. Its
Fourier coefficients have been known for a long time
\cite{VT,BumpGL3,Pioline:2009qt}, see \cite{Goldfeld,FGKP} for textbook
accounts. In string theory, the series of order $3/2$ appears in the
$R^4$ threshold corrections of type IIB string theory compactified on a
two-torus \cite{Kiritsis:1997em}, where it generalizes the $\SL(2,\Z)$
Eisenstein series of the ten-dimensional theory
\cite{GreenGutperle,GreenVanhove}, see also \cite{ObersPioline}. What is
new here is the identification of the massive families inside these
coefficients.

The construction uses the maximal parabolic subgroup $P_{2,1}$, whose
Levi factor contains the $\SL(2)$ that acts as the modular group in our context.
In the Iwasawa coordinates of Section~\ref{sec:overview}, a point of the
symmetric space is given by $\tau\in\HH$, a positive Cartan coordinate
$y$, and two real coordinates $(x_2,x_3)$ on the abelian unipotent
radical $U_{2,1}$ of $P_{2,1}$. We set
\[
 z=x_3-x_2\tau,\qquad \mu=y.
\]
The starting point is an exact operator identity. The part $\Delta_z$
of the $\SL(3)$ Laplacian that differentiates along $U_{2,1}$ is
\[
 \Delta_z=y\,\Delta^{\rm Jac}_{z,0,0},
\]
that is, $y$ times the index-zero Jacobi Laplacian of
\cite{Berg:2019jhh}, see
\eqref{modewise}. The additional Cartan coordinate thus provides the
mass, and the two unipotent coordinates provide the elliptic variable.
Geometrically, at fixed $\mu$ and $\tau$ the periodic coordinates
$(x_2,x_3)$ parametrize a flat two-torus of area $1/\mu$, and the
Fourier frequencies along $U_{2,1}$ label its Laplace
spectrum \eqref{elliptic-torus-geometry}. The remaining task is to
assemble the Fourier coefficients of $E^{\min}$ along $U_{2,1}$ into
globally covariant massive families.

Our first main result is that this can be done exactly. The Fourier
expansion of $E^{\min}$ along $U_{2,1}$ takes the form
\[
 E^{\min}(g;s)=y^{s/3}\Big[\,2\zeta(2s)E_s(\tau)
 +\frac{4\pi^{2s-1}\Gamma(1-s)}{\Gamma(s)}
  \sum_{N\ge1}\sigma_{2s-2}(N)\,\mathcal E_{1-s,\,N^2y}(Nz;\tau)\Big]
 +\frac{2\pi\zeta(2s-2)}{s-1}\,y^{1-2s/3},
\]
where $\sigma_a(N)$ is the sum of the $a$-th powers of the divisors of
$N$, see \eqref{parabolic-expansion} and Section~\ref{sec:primitive}.
The terms without $z$ are the constant terms along $U_{2,1}$. The sum
over $N$ is the entire oscillatory part $E_{\rm osc}$ of the expansion,
and it is a \emph{tower} of massive Eisenstein series. The member
labelled by $N$ has mass $N^2y$ and elliptic argument $Nz$, which is the
pattern of the KK masses $\mu_N$ above. The massless and the massive
parts carry the same power of $y$. The
massive series enter with spectral parameter $1-s$, and the shift comes from
the two-dimensional Poisson summation that produces the expansion. For
$y>0$ the identity holds for all $s$ as an identity of meromorphic
functions. In Section~\ref{sec:Jacobi} the same tower is written in
terms of the massive Kronecker--Eisenstein series of
\cite{Berg:2019jhh}, which absorb the divisor sums, see
\eqref{MKEtower}. There we establish the Jacobi transformation law and
verify both differential conditions of Section~\ref{massiveprel}
directly on the lattice sums.
The full oscillatory part of the classical expansion is therefore a
massive Maass--Jacobi form of weight and index zero, with the geometric
mass $\mu=y$, see \eqref{dressedG}. For the series $E^{\min}$ this makes
the suggestion of \cite[Section~6]{Berg:2019jhh} precise. The direct
verification of the cubic
condition is needed, since the Jacobi cubic operator
\eqref{Jacobi-cubic} is not the
corresponding boundary coefficient of the cubic Casimir operator of
$\SL(3)$ (Appendix~\ref{app:C3}).

The member $N$ of the tower consists of the Fourier modes
$e^{2\pi i(px_2+rx_3)}$ whose frequency $(p,r)$ has greatest common
divisor $N$, and its weight $\sigma_{2s-2}(N)$ is, up to a power of $N$,
the divisor sum of the classical Fourier coefficients
\eqref{KroneckerEis}. The Levi $\SL(2,\Z)$ preserves the greatest common
divisor of a frequency, so each member is separately compatible with
the modular action. Our second main result isolates the first member.
Let $\Pi_{\rm prim}$ denote the projection onto the Fourier characters
with $p$ and $r$ coprime, defined in \eqref{primitive-projector}. It
selects the term $N=1$, and at the elliptic origin it gives
\[
 \mathcal E_{1-s,\mu}(\tau)
 =\frac{\pi^{1-2s}\,\Gamma(s)}{4\,\Gamma(1-s)}\;\mu^{-s/3}
   \Bigl[\Pi_{\rm prim}E_{\rm osc}(g;s)\Bigr]_{z=0},
 \qquad \mu=y ,
\]
which is \eqref{primitive-extraction} with its normalizations written
out. We recover the massive Eisenstein series of \cite{MassiveThetaLifts} from the $\SL(3)$ series, and the identity is exact for every
$\mu>0$. At $s=0$, where the massive series is of order one, the
right-hand side becomes a derivative of $E_{\rm osc}$ with respect to
its spectral parameter, \eqref{primitive-order-one}. Before evaluation at $z=0$ the projected
tower is itself a massive Jacobi family \eqref{primitive-equations}.
After the factor $\mu^{s/3}$ is restored, it is a joint eigenfunction of
the quadratic and cubic Casimir operators of $\SL(3)$, with the
eigenvalues of $E^{\min}$, see \eqref{primitive-joint-Casimirs}.

This is a more precise statement than the conjecture of
\cite[Section~6]{MassiveThetaLifts}. The massive Eisenstein
series is not a single Fourier coefficient of $E^{\min}$. It is the sum
of one coefficient over its orbit under the modular group. Let
$\Psi_{1,0}$ denote the Fourier coefficient of $E^{\min}$ at the
frequency $(p,r)=(1,0)$, given in \eqref{pray-exact}. Then
\[
 \mathcal E_{1-s,\mu}(\tau)
 =\frac{\pi^{1-2s}\,\Gamma(s)}{2\,\Gamma(1-s)}\;\mu^{-s/3}
   \sum_{\gamma\in\Gamma_\infty\backslash\SL(2,\Z)}
   \Psi_{1,0}(\mu,\Im\gamma\tau;s),\qquad \mu=y ,
\]
as we show in Section~\ref{sec:pray}. The massive Eisenstein
series is thus the Poincar\'e series of a Fourier coefficient of the
$\SL(3)$ series, in the same way as $E_s(\tau)$ is the Poincar\'e series
of $\tau_2^s$.

The expansion along $U_{2,1}$ is not the only Fourier expansion of
$E^{\min}$, and the comparison with the alternative explains why the
covariant massive objects are lattice sums. The full upper-triangular
unipotent group $N$ of $\SL(3)$ is a three-dimensional Heisenberg
group. Its \emph{non-abelian Fourier expansion}
\eqref{Heisenberg-expansion} consists of an abelian part, carried by
the characters of $N$, and of sectors of nonzero central charge,
carried by its infinite-dimensional representations
\cite{Pioline:2009qt}. In Section~\ref{section:generalFourierexpansion}
and Appendix~\ref{app:Heisenberg} we derive this expansion, compute all
its coefficients for $E^{\min}$ from the lattice sum, and relate the
two polarizations of the sectors with nonzero central charge by an
explicit Fourier transform. The abelian part has two channels, which
we call electric and magnetic. The first is the Fourier coefficient of the ordinary massless Eisenstein
series $E_s(\tau)$ times $2\zeta(2s)y^{s/3}$, as in \eqref{qraymatch}.
In the second the mass enters the Bessel argument. A single mode of
this channel already satisfies the scalar mass equation of the tower
\eqref{pray-Jacobi-eq}, although it is not modular by itself. The
sectors of nonzero central charge are explicit Schr\"odinger
wavefunctions \eqref{explicit-NA}, with the controlled Gaussian limit
\eqref{Psi0}. The Levi $\SL(2)$ normalizes $U_{2,1}$ but not $N$. It
therefore preserves the lattice of frequencies $(p,r)$, while it mixes
the sectors of fixed central charge. For this reason we establish
Jacobi covariance on the lattice sums of
Section~\ref{sec:massive-content} and use the Heisenberg expansion to
understand their components.

Finally, the same lattice Eisenstein series relates several quantities
attached to physical tori (Section~\ref{sec:connections}). At $z=0$ the
tower, in the form \eqref{MKEtower}, consists of the massive scalar lattice sums of Aggarwal and
Barnich for a two-torus \cite{AggarwalBarnich}, at the masses $n^2y$
and with $1-s$ in place of their dimension-dependent order, see
\eqref{AB-Emin}. At the pole $s=3/2$ of $E^{\min}$ the finite part is
the classical Kronecker limit formula for ternary lattices
\cite{Terras1973,Efrat,BumpGoldfeld}, and we show that its logarithmic
sum is the value of the tower at $s=3/2$, with the divisor coefficients
\eqref{gcd-coefficient}. For a massless Dirac fermion on a flat
three-torus, whose partition functions were studied by Cappelli,
Randellini and Sisti \cite{Cappelli:2016xwp}  (see also e.g.\ \cite{Hsieh:2015xaa}), we consider the seven
spin structures $\epsilon\in\{0,1\}^3$, $\epsilon\ne0$, without zero
modes. Sublattices of index four express the corresponding determinant
magnitudes $|Z^F_{\epsilon/2}|$ through derivatives at $s=0$ of
ordinary lattice Eisenstein series, \eqref{CRS-dirac-magnitude}. Each
magnitude depends on the shape of the torus, but their product does
not:
\[
 \prod_{\epsilon\ne0}|Z^F_{\epsilon/2}|=4
\]
for every flat three-torus, see \eqref{CRS-spin-product}. This is the
three-dimensional analogue of the Jacobi identity
$\theta_2\theta_3\theta_4=2\eta^3$, to which the same argument reduces
on a two-torus.

Several questions are left open, and we collect them in
Section~\ref{sec:principal}. The coordinate $\mu$ is a modulus of the
symmetric space and not a spectral parameter, so a spectral reduction
along the noncompact mass direction is a separate problem. The series
$E^{\min}$ is degenerate, and the generic principal series of $\SL(3)$
has Fourier coefficients that are absent here. Massive forms of nonzero
Jacobi index and a uniform treatment of the limit $\mu\to0$ of the
tower also remain to be understood.

\subsection{Outline and notation}
\label{sec:intro-outline}
This paper is structured as follows. In Section~\ref{MassivePrelims} we
recall the massive families and the differential equations to be
recovered. In Section~\ref{sec:massive-content} we introduce the
coordinates, derive the Fourier expansion along the maximal parabolic,
identify it with the tower of massive Jacobi lattice sums, and perform
the primitive extraction. Section~\ref{section:generalFourierexpansion}
treats the non-abelian Fourier expansion along the Heisenberg group and
its individual channels, and writes the primitive family as a
Poincar\'e series. Section~\ref{sec:connections} begins with the
heat trace of the elliptic torus and its KK reading, then develops the
partition-function and limit-formula applications. In
Section~\ref{sec:principal} we collect the open questions and
distinguish the mass coordinate from a spectral reduction on moduli
space. Appendix~\ref{app:Heisenberg} derives the Fourier expansions
used throughout: first for an arbitrary function on the Heisenberg
quotient, including its two polarizations, and then coefficient by
coefficient for $E^{\min}$. Appendix~\ref{app:C3} records the
cubic-operator comparison. Appendix~\ref{app:Green} is not needed for
the results above: it records how the scalar Green function on the
physical three-torus of Section~\ref{sec:CRS-determinants} is related to
the same lattice Eisenstein series, through the classical phase--shift
reflection formula.\footnote{Mathematica notebooks with representative
calculations from this paper are available at
\url{https://github.com/mberg-swe/massive-maass-jacobi-from-sl3}.}

Let us fix some notation. Throughout, $s$ is the spectral parameter of
$E^{\min}$, and $s'=1-s$ is the order of the massive series that it
produces. The mass parameter is always $\mu$, and the symbols $\mu_N$,
$\mu_n$ and $\mu_{\rm eff}$ denote its values on individual modes. The
integer $n$ labels the members of the tower \eqref{MKEtower}, $(p,r)$ are the Fourier
frequencies along $U_{2,1}$, $q$ is the frequency in $\tau_1$, and $k$
is the central charge on the Heisenberg group. In the Schr\"odinger
polarization \eqref{Heisenberg-expansion} the letter $n$ instead denotes
a shifted position label, as in \cite{Pioline:2009qt}. Lattice sums over
$\Z^2$ are written with $(m,n)$ in Section~\ref{MassivePrelims} and with
$(r,\ell)$ from Section~\ref{sec:Jacobi} on, to keep them apart from the
tower label. The massive Eisenstein series
$\mathcal E_{s,\mu}(z;\tau)$ is a sum over coprime pairs, and
$\mathcal E_{s,\mu}(\tau)$ is its value at $z=0$, as in
\cite{MassiveThetaLifts}. We write $\mathcal K_v(X)=X^{-v}K_v(X)$ for the rescaled
Bessel function, $\sigma_a$ for the divisor function, and
$\sigma^{\pm}_a=2\sigma_a$ for the corresponding sum over signed
divisors \eqref{signed-divisors}.

\section{Massive Maass--Jacobi forms}
\label{MassivePrelims}
We first describe the lower-rank objects that we will recover from
$\SL(3)$. The framework of \cite{Berg:2019jhh} separates two
requirements: modular or
Jacobi covariance, and differential equations in the mass parameter.
We fix the normalizations of these equations, introduce the primitive
massive Eisenstein family, and record its Fourier coefficients. These
formulas provide the comparison for the construction in
Section~\ref{sec:massive-content} and for the individual channels in
Section~\ref{section:generalFourierexpansion}.

\subsection{Normalizations and differential operators}
\label{prel}
The comparison with $\SL(3)$ depends on the normalization of the ordinary
Eisenstein series and the signs of the differential operators. We record
these conventions together with the Jacobi transformation law.
Write $\tau=\tau_1+i\tau_2\in\HH$ and use the primitive normalization
\be\label{nonholo}
 E_s(\tau)=\frac12\sum_{\gcd(m,n)=1}
 \frac{\tau_2^s}{|m+n\tau|^{2s}},\qquad \Re s>1.
\ee
The factor $1/2$ comes from identifying the pair $(m,n)$ with $(-m,-n)$.
We write
\[
 \xi(v)=\pi^{-v/2}\Gamma(v/2)\zeta(v),\qquad
 \sigma_a(N)=\sum_{d>0,\ d\mid N}d^a\quad (N>0).
\]
The Fourier expansion is
\be\label{SL2fourier}
 E_s(\tau)=\tau_2^s+\frac{\xi(2s-1)}{\xi(2s)}\tau_2^{1-s}
       +\sum_{q\ne0}f_q^{(0)}(\tau_2)e^{2\pi i q\tau_1},
\ee
where
\be\label{sl2coeff}
 f_q^{(0)}(\tau_2)=\frac{2}{\xi(2s)}\sqrt{\tau_2}\,
 |q|^{s-1/2}\sigma_{1-2s}(|q|)
 K_{s-1/2}(2\pi|q|\tau_2).
\ee
This series has a meromorphic continuation in $s$, with a simple
pole at $s=1$. Our sign convention for the weight-$w$ hyperbolic
Laplacian is
\be\label{Delta}
 \Delta_{\tau,w}=-4\tau_2^2\partial_\tau\partial_{\bar\tau}
          +2iw\tau_2\partial_{\bar\tau},\qquad
 \Delta_{\tau,0}E_s=-s(s-1)E_s.
\ee
The operator used for $\SL(3)$ below has the opposite sign convention:
its $\tau$-part in \eqref{LB} is $\Delta_\tau=-\frac12\Delta_{\tau,0}$.

The weight-$w$, index-$m$ Jacobi transformation law is
\begin{align}\label{jacobi-law}
 &\phi\left(\frac{a\tau+b}{c\tau+d},
       \frac{z+\lambda\tau+\eta}{c\tau+d}\right) \nonumber\\
 &\quad=(c\tau+d)^w
 \exp\left[2\pi i m\left(
 \frac{c(z+\lambda\tau+\eta)^2}{c\tau+d}
       -\lambda^2\tau-2\lambda z\right)\right]\phi(\tau,z),
\end{align}
where $\left(\begin{smallmatrix}a&b\\c&d\end{smallmatrix}\right)\in\SL(2,\Z)$
and $\lambda,\eta\in\Z$, see \cite{EichlerZagier} and, in the present
conventions, \cite[Section~3.1]{Berg:2019jhh}.

Here, we will only consider weight and index zero. Set
\be\label{JacobiLap}
 \Delta^{\rm Jac}_{z,0,0}=2\tau_2\partial_z\partial_{\bar z}.
\ee
The cubic Casimir operator of the Jacobi group was introduced in the
context of Maass--Jacobi forms in \cite{Pitale}, see also
\cite{BringmannRichter}. At weight and index zero it is
\cite{Berg:2019jhh}
\be\label{Jacobi-cubic}
 C_{0,0}=-4\tau_2z_2
   (\partial_z\partial_{\bar z}^2+\partial_z^2\partial_{\bar z})
 -4\tau_2^2
   (\partial_{\bar\tau}\partial_z^2+\partial_\tau\partial_{\bar z}^2),
 \qquad z_2=\Im z.
\ee
Coefficients are placed to the left of derivatives. In this formula
$\partial_\tau,\partial_{\bar\tau}$ hold $z,\bar z$ fixed.

\subsection{Massive equations and the primitive Eisenstein family}
\label{massiveprel}
The mass parameter extends the space on which the differential equations
act, while the modular transformation law remains fixed. We recall the
defining conditions and the primitive lattice family that will be extracted
from the higher-rank series in Section~\ref{sec:primitive}.
A massive Maass form \cite[Definition~1]{Berg:2019jhh} is a smooth family
on $\HH\times\R_{>0}$ with modular transformation law and polynomial cusp
growth, satisfying
\[
 \Delta_{\tau,w}f_\mu
  =(g_2(\mu)\partial_\mu^2+g_1(\mu)\partial_\mu+g_0(\mu))f_\mu .
\]
A weight-zero, index-zero massive Maass--Jacobi form additionally depends
on $z$, obeys \eqref{jacobi-law}, has polynomial cusp growth for fixed
$z,\mu$, and satisfies both
\be\label{MJdefinition}
 C_{0,0}\phi_\mu=\lambda_3\phi_\mu,\qquad
 \Delta^{\rm Jac}_{z,0,0}\phi_\mu
 =-(G_2(\mu)\partial_\mu^2+G_1(\mu)\partial_\mu+G_0(\mu))\phi_\mu ,
\ee
with scalar smooth functions $G_j$ \cite[Definition~2]{Berg:2019jhh}.
Here $\mu>0$. A limit at $\mu=0$ is an additional property, not part of
the definition.

Our primitive massive Eisenstein family is
\be\label{MJ0}
 \mathcal E_{s,\mu}(\tau)
 =\frac{\pi^s}{\Gamma(s)}
 \sum_{\gcd(m,n)=1}
 \left(\frac{\sqrt{\mu\tau_2}}{|m\tau+n|}\right)^s
 K_s\left(2\pi\sqrt{\frac{\mu}{\tau_2}}|m\tau+n|\right).
\ee
Equivalently, with $\Gamma_\infty$ including
$-\mathrm{Id}$,\footnote{The normalization is fixed by the seed
$\sigma_\mu$, which is that of \cite[Section~2.3]{MassiveThetaLifts}.}
\be\label{Poinc0}
 \mathcal E_{s,\mu}(\tau)
 =\sum_{\gamma\in\Gamma_\infty\backslash\SL(2,\Z)}
 \sigma_\mu(\Im\gamma\tau),\qquad
 \sigma_\mu(t)=\frac{2\pi^s}{\Gamma(s)}
     (\mu t)^{s/2}K_s(2\pi\sqrt{\mu/t}).
\ee
For positive $\mu$ the lattice sum and its derivatives converge locally
uniformly. The seed and hence its Poincar\'e series obey
\be\label{massive-Maass-eq}
 \Delta_{\tau,0}\mathcal E_{s,\mu}
 =\left[-\mu^2\partial_\mu^2+2(s-1)\mu\partial_\mu-s(s-1)\right]
       \mathcal E_{s,\mu}.
\ee
One way to see this is to use
$(t\partial_t+\mu\partial_\mu)\sigma_\mu=s\sigma_\mu$.
The family has polynomial cusp growth and approaches $E_s$ as
$\mu\to0^+$ for $\Re s>1$. As a $z$-independent function it also satisfies
the index-zero Jacobi conditions, with $\lambda_3=0$ and $G_j=0$.

\subsection{Fourier coefficients and the small-mass comparison}
\label{FourierMassive}
To recognize this family inside a higher-rank construction, we need to
know how a nonzero mass changes its modular Fourier coefficients.
The exact expression below will also distinguish primitive extraction
from selecting the electric channel of the Heisenberg expansion (Section~\ref{sec:qray}).
The nonzero $\tau_1$ Fourier coefficient of \eqref{MJ0}, obtained by
unfolding \eqref{Poinc0}, is \cite[Section~2.3]{MassiveThetaLifts}
\begin{align}\label{MJ0-fourier}
 f_{\mu,q}(t)
  =\frac{2\pi^s}{\Gamma(s)}t^{3/4-s/2}
  \sum_{c>0}S(0,q;c)c^{-2s}
  (q^2t+\mu c^2)^{s/2-1/4}
  K_{s-1/2}\left(2\pi\sqrt t\sqrt{q^2t+\mu c^2}\right),
 \quad q\ne0 ,
\end{align}
where $S(0,q;c)$ is the Ramanujan sum
\[
 S(0,q;c)=\sum_{d\bmod c,\ (c,d)=1}e^{2\pi iqd/c}.
\]
Setting $\mu=0$ and using
\[
 \sum_{c>0}S(0,q;c)c^{-2s}
   =\frac{\sigma_{1-2s}(|q|)}{\zeta(2s)}
\]
recovers \eqref{sl2coeff}. The identity holds in the half-plane of
absolute convergence and extends by meromorphic continuation.

The expression $q^2t+\mu c^2$ explains how a genuine mass deformation
changes the Fourier kernel. For fixed $c$ one can expand in $\mu$, but
this expansion is not uniform in $c$. We therefore use
\eqref{MJ0-fourier}, rather than assume that the full Fourier coefficient
has a convergent Taylor series at $\mu=0$. In particular, statements
about higher coefficients obtained by formal summation need their own
continuation or asymptotic argument. Our comparison with the
electric channel of the $\SL(3)$ series below needs only the exact massless coefficient
$f_q^{(0)}$.

\section{The \texorpdfstring{$\SL(3)$}{SL(3)} series and its maximal parabolic Fourier expansion}
\label{sec:massive-content}
We now construct the massive families of Section~\ref{MassivePrelims}
from a single $\SL(3)$ lattice Eisenstein series. The argument has three steps.
We choose coordinates that identify the additional Cartan modulus with
the mass, use Poisson summation to obtain the full parabolic expansion,
and assemble its oscillatory terms into Jacobi lattice sums. This gives
the exact tower \eqref{MKEtower} of massive Kronecker--Eisenstein
series. Primitive projection then yields
\eqref{primitive-extraction}, the direct recovery of the primitive
massive Eisenstein family at positive mass.

\subsection{Coordinates and the quadratic Casimir}
\label{sec:overview}
The selected Levi subgroup should act on the upper-half-plane variable
$\tau$, with the remaining coordinates providing $z$ and $\mu$.
The following Iwasawa representative makes this separation explicit:

\be\label{gJac}
 g=
 \begin{pmatrix}1&x_1&x_3\\0&1&x_2\\0&0&1\end{pmatrix}
 \begin{pmatrix}y_1&0&0\\0&y_2/y_1&0\\0&0&1/y_2\end{pmatrix}
 =
 \begin{pmatrix}
 y^{1/6}\tau_2^{1/2}&y^{1/6}\tau_1\tau_2^{-1/2}&y^{-1/3}x_3\\
 0&y^{1/6}\tau_2^{-1/2}&y^{-1/3}x_2\\
 0&0&y^{-1/3}
 \end{pmatrix},
\ee
where
\be\label{dict}
 y=y_2^3,\qquad \tau_1=x_1,\qquad
 \tau_2=\frac{y_1^2}{y_2},\qquad
 \tau=\tau_1+i\tau_2,\qquad z=x_3-x_2\tau .
\ee
The series is the full lattice sum
\be\label{EminDef}
 E^{\min}(g;s)=\sum_{m\in\Z^3\setminus\{0\}}
       [m(gg^T)^{-1}m^T]^{-s},\qquad \Re s>\frac32 .
\ee
This normalization, rather than a primitive $\Z^3$ normalization, is used
throughout. It is invariant under $\SL(3,\Z)$ by lattice reindexing.

In these coordinates the operator $\Delta=\tfrac12 C_2$ is
\begin{align}\label{LB}
 \Delta&=\Delta_y+\Delta_\tau+\Delta_z,\nonumber\\
 \Delta_y&=\frac32y^2\partial_y^2,\qquad
 \Delta_\tau=\frac12\tau_2^2(\partial_{\tau_1}^2+\partial_{\tau_2}^2),\qquad
 \Delta_z=\frac{y}{2\tau_2}
   \left(|\tau|^2\partial_{x_3}^2
         +2\tau_1\partial_{x_2}\partial_{x_3}
         +\partial_{x_2}^2\right).
\end{align}
Here the $\tau$ derivatives hold $x_2,x_3$ fixed, not $z,\bar z$.
Direct differentiation of an arbitrary lattice summand gives
\be\label{minCas}
 \Delta E^{\min}=\lambda_s E^{\min},\qquad
 \lambda_s=\frac13s(2s-3),\qquad
 C_2E^{\min}=\frac23s(2s-3)E^{\min}.
\ee
For comparison with Pioline--Persson (PP) \cite{Pioline:2009qt}, the
dictionary is
\be\label{PPdict}
 e^\phi=\sqrt{y\tau_2},\quad
 t_{\rm PP}=\frac{y^{1/6}}{\sqrt{\tau_2}},\quad
 \zeta=-x_1,\quad \tilde\zeta=-x_2,\quad
 \sigma=2x_3-x_1x_2,\quad \nu=y^{-1}.
\ee
Their alternative coordinates satisfy
$\tau_{\rm PP}=-\bar\tau$, $c_0=-x_2$, $\psi=-x_3$.
Thus $z_{\rm PP}=\psi+\tau_{\rm PP}c_0=-\bar z$.

At fixed $\tau$, the chain rule now gives the operator identity
\be\label{modewise}
 \Delta_z=y\Delta^{\rm Jac}_{z,0,0},\qquad
 \Delta_z e^{2\pi i(p x_2+r x_3)}
   =-\frac{2\pi^2y}{\tau_2}|p+r\tau|^2 e^{2\pi i(p x_2+r x_3)} .
\ee
This identifies the invariant mass parameter as $\mu=y$ in the
normalization of \cite{Berg:2019jhh}. The sign in $z=x_3-x_2\tau$ matters here: with a plus
sign in \eqref{dict}, the mixed derivative of the Jacobi Laplacian
would be reversed and the identity would fail.

The identification is the geometric form of the Kaluza--Klein example
of Section~\ref{sec:intro-background}. For a rectangular three-torus
with periods $2\pi R_0,2\pi R_1,2\pi R_2$, the mode $N$ around the
third circle has mass $m_N=|N|R_1/R_2$ in units of $1/R_1$, the
remaining two-torus has $\tau_2=R_0/R_1$, and
\[
 \mu_N=m_N^2\tau_2=N^2\frac{R_0R_1}{R_2^2}.
\]
Exchanging the first two circles changes $m_N$ and $\tau_2$ but
preserves $\mu_N$, the invariant combination of
\cite[Section~1.1]{Berg:2023pca}. In the physical-torus dictionary
\eqref{CRS-mass-dictionary} the shape coordinate $y$ is precisely
$R_0R_1/R_2^2$. The example explains the invariant mass combination,
while the parabolic expansion below determines the precise lattice sums and
their weights.

The Fourier labels also have a direct geometric interpretation. In the
invariant normalization
$ds^2=2\operatorname{Tr}[\operatorname{sym}(g^{-1}dg)^2]$, the frame
\eqref{gJac} gives
\be\label{coset-metric}
 ds^2=\frac{|d\tau|^2}{\tau_2^2}
      +\frac{d\mu^2}{3\mu^2}
      +\frac{(dx_3-\tau_1dx_2)^2+\tau_2^2dx_2^2}{\mu\tau_2},
\ee
whose scalar Laplacian is $2\Delta$. At fixed $\mu=y$ and $\tau$, the
unit-period coordinates $(x_2,x_3)$ form a torus in this metric, with
\be\label{elliptic-torus-geometry}
 ds^2_{T^2}=\frac{|dx_3-\tau dx_2|^2}{\mu\tau_2},\qquad
 \operatorname{Area}(T^2)=\frac1\mu,\qquad
 \lambda_{p,r}=4\pi^2\mu\frac{|p+r\tau|^2}{\tau_2}.
\ee
Here $\lambda_{p,r}$ is the eigenvalue of the positive torus Laplacian
on $e^{2\pi i(px_2+rx_3)}$. In the normalization \eqref{LB}, this
operator is $-2\Delta_z$. Thus the quadratic form in the Fourier
expansion is the spectrum of a compact slice of the parabolic geometry.

Note that this torus is in moduli space. It is distinct from the physical torus
used for the partition functions in Section~\ref{sec:connections}.
Its full Laplace spectrum contains all integer characters, including
the constant mode and nonprimitive frequencies. The primitive extraction
below selects a subset of those characters.

\subsection{Fourier expansion along the maximal parabolic}
\label{sec:parabolic}
Having identified the coordinates and the mass, we expand $E^{\min}$ in
the unipotent coordinates. Since $E^{\min}$ is invariant under
$\SL(3,\Z)$, it is in particular invariant under the integral points
$N(\Z)$ of the upper-triangular unipotent group $N$, whose element
$N(x_1,x_2,x_3)$ is the first factor in \eqref{gJac}. Left
multiplication by $N(a,b,c)$ with $a,b,c\in\Z$ acts by
$x_1\mapsto x_1+a$, $x_2\mapsto x_2+b$, $x_3\mapsto x_3+c+ax_2$. This
group is a three-dimensional Heisenberg group: it is not abelian, and
its center $Z=\{N(0,0,c)\}$ is the commutator subgroup $[N,N]$. Because
$N$ is not abelian, its Fourier theory is not an expansion in
simultaneous characters of the three unipotent coordinates: every
unitary character of $N$ is trivial on the center, so the characters of
$N$ see only the dependence on $(x_1,x_2)$ and miss the part of
$E^{\min}$ that varies along $x_3$. There are two ways to proceed, and
we use both. One can expand along an abelian subgroup of $N$, in its
characters, which gives an ordinary Fourier series. In this section we
expand along the two-dimensional abelian radical
\[
 U_{2,1}=\left\{\begin{pmatrix}1&0&x_3\\0&1&x_2\\0&0&1\end{pmatrix}\right\}
\]
of the maximal parabolic subgroup $P_{2,1}$. The $\SL(2)$ in its Levi
factor acts on $\tau$ and normalizes $U_{2,1}$, so the resulting
coefficients, indexed by a pair of integers $(p,r)$, carry the modular
action used in Section~\ref{sec:Jacobi}. Alternatively, one can expand
along the full Heisenberg group. This is the non-abelian Fourier
expansion of Section~\ref{section:generalFourierexpansion} and
Appendix~\ref{app:Heisenberg}, which decomposes $E^{\min}$ into
irreducible unitary representations of $N$: its abelian part is carried
by the characters of $N$, and each sector of nonzero central charge by
an infinite-dimensional Schr\"odinger representation, whose coefficient
functions can be written in either of two polarizations, adapted to the
abelian subgroups $U_{2,1}$ and $U_{1,2}=\{N(x_1,0,x_3)\}$.
Appendix~\ref{app:Heisenberg} derives both expansions from the lattice
sum \eqref{EminDef} and relates them.

Invariance under $U_{2,1}(\Z)\cong\Z^2$ means that, at fixed $y$ and
$\tau$, the function $E^{\min}$ is doubly periodic in $(x_2,x_3)$ and so
has an ordinary Fourier series
\[
 E^{\min}(g;s)=\sum_{(p,r)\in\Z^2}E_{(p,r)}(y,\tau;s)\,e^{2\pi i(px_2+rx_3)},
 \qquad
 E_{(p,r)}=\int_{[0,1]^2}E^{\min}(g;s)\,e^{-2\pi i(px_2+rx_3)}\,dx_2\,dx_3 .
\]
There is no expansion in  $x_1=\tau_1$: the coefficients are
functions of $y$ and of the full modular variable $\tau$. Keeping both
elliptic labels $(p,r)$ together is what allows the Levi modular action
to be recovered in the lattice sums of the next subsection. The term
$(p,r)=(0,0)$ is the constant term along $U_{2,1}$. The rest is the
oscillatory part. Define
\be\label{signed-divisors}
 \mathcal K_v(X)=X^{-v}K_v(X),\qquad
 \sigma^{\pm}_a(N)=\sum_{\substack{d\in\Z\setminus\{0\}\\d\mid N}}|d|^a
          =2\sigma_a(|N|),\qquad N\ne0 ,
\ee
and $\sigma^{\pm}_a(k,\ell)=2\sigma_a(\gcd(|k|,|\ell|))$ when
$(k,\ell)\ne(0,0)$. This sum over signed divisors plays the role of the
instanton measure $\mu_a$ of \cite[Eq.~(3.42)]{Pioline:2009qt}. (Here we do not
use that symbol, since we reserve $\mu$ for mass.)
We also set
\be\label{Cs}
 C_s=\frac{2\pi^s(2\pi)^{1-s}}{\Gamma(s)},\qquad
 \delta_s=1-\frac{2s}{3},\qquad
 E_s^{\rm full}(\tau)=2\zeta(2s)E_s(\tau).
\ee
Then, for $\Re s>3/2$,
\be\label{parabolic-expansion}
 E^{\min}(g;s)=
 y^{s/3}E_s^{\rm full}(\tau)
 +\frac{2\pi\zeta(2s-2)}{s-1}\,y^{\delta_s}
 +E_{\rm osc}(y,\tau,x_2,x_3;s),
\ee
with the exact Fourier series
\be\label{KroneckerEis}
 E_{\rm osc}
 =C_s y^{\delta_s}
 \sum_{(p,r)\ne(0,0)}
  2\sigma_{2-2s}\bigl(\gcd(|p|,|r|)\bigr)
  \mathcal K_{1-s}\left(2\pi\sqrt{\frac{y}{\tau_2}}|p+r\tau|\right)
  e^{2\pi i(p x_2+r x_3)} .
\ee
Here and below $\gcd(0,|r|)=|r|$, and for $\boldsymbol r=(p,r)$ we write
$u_{\boldsymbol r}=|p+r\tau|^2/\tau_2$ for the quadratic form in the
Bessel argument. This is the maximal-parabolic expansion of
\eqref{EminDef}, equivalently PP \cite[Eqs.~(B.2)--(B.8)]{Pioline:2009qt},
with all constants explicit. 
Appendix~\ref{app:H-Emin-parabolic} carries this
out in detail. See also \cite{Terras1973} for the general
Bessel-series expansion of lattice zeta functions and
\cite[Eqs.~(A.2)--(A.4)]{Kiritsis:1997em}. The terms with $r=0$ and
$p\ne0$ are part of $E_{\rm osc}$. In the expansion of
Section~\ref{section:generalFourierexpansion} they have central charge
zero and form its magnetic channel.

\subsection{The massive Jacobi lattice sums}
\label{sec:Jacobi}
Now we regroup the terms of the parabolic expansion at
fixed Poisson label $n$, identify each lattice sum with a massive
Kronecker--Eisenstein series, and derive the scalar mass equation of the full
oscillatory sum. This supplies both the global transformation law and
the differential conditions from Section~\ref{MassivePrelims}.
There is some risk of confusion from using $n$ both as label of the tower, and as dummy index $n$ in the
$(m,n)$ lattice sums of Section~\ref{massiveprel}. Here we use
$(r,\ell)$ for the lattice indices to keep the two roles separate.
For $n\in\Z\setminus\{0\}$ define
\be\label{Phi-lattice}
 \Phi_{n,s}(\mu,\tau,z)=
 \sum_{(r,\ell)\ne(0,0)}
 h_{n,s}\left(\mu\frac{|r\tau+\ell|^2}{\tau_2}\right)
 \exp\left[\frac{2\pi in}{\tau_2}
                 \Im((r\tau+\ell)\bar z)\right],
 \quad
 h_{n,s}(x)=\mathcal K_{1-s}(2\pi|n|\sqrt x).
\ee
The phase, which we denote by $e_n$, is $e^{2\pi in(\ell x_2+r x_3)}$ in
the coordinates \eqref{dict}.
Before collecting divisors, \eqref{KroneckerEis} is therefore
\be\label{fixedL-decomposition}
 E_{\rm osc}=C_s\mu^{\delta_s}
       \sum_{n\ne0}|n|^{2-2s}\Phi_{n,s}(\mu,\tau,z),\qquad \mu=y .
\ee
These lattice sums have the form considered in
\cite[Theorem~3.4]{Berg:2019jhh}, with $a=1$ and $b=0$. That theorem is
stated for $b>0$, for profiles in the class $\mathcal S$ of
\cite{Berg:2019jhh} and for real coefficients in its radial equation, so
it does not cover $h_{n,s}$ as it stands. However, we do not rely on the theorem: the
transformation law and the differential equations are verified directly
below. What we do use is the explicit massive Kronecker--Eisenstein
series of \cite[Corollary~3.5]{Berg:2019jhh}. As we now show,
$\Phi_{n,s}$ is a multiple of that series, taken at mass $n^2\mu$ and
argument $nz$. For $z=\alpha\tau+\beta$ we write it as
\be\label{MKEseries}
 \mathcal E^{\rm full}_{s',\mu'}(z;\tau)
 =\frac{2\pi^{s'}}{\Gamma(s')}\sum_{(r,\ell)\ne(0,0)}
 \left(\frac{\sqrt{\mu'\tau_2}}{|r\tau+\ell|}\right)^{s'}
 K_{s'}\left(2\pi\sqrt{\frac{\mu'}{\tau_2}}\,|r\tau+\ell|\right)
 e^{2\pi i(r\beta-\ell\alpha)} .
\ee
Each term is the seed $\sigma_{\mu'}$ of \eqref{Poinc0}, evaluated at
$\tau_2/|r\tau+\ell|^2$, times a phase. The superscript indicates the
sum over all nonzero lattice points, as in $E^{\rm full}_s$ of
\eqref{Cs}. The series of \cite[Corollary~3.5]{Berg:2019jhh} is the
same sum with the prefactor $2$ in place of $2\pi^{s'}/\Gamma(s')$.
With $z=x_3-x_2\tau$, that is $\alpha=-x_2$ and $\beta=x_3$, its phase at
the argument $nz$ is exactly $e_n$. Writing $\mathcal K_{1-s}$ in terms of
$K_{s-1}=K_{1-s}$ and collecting the powers of $\mu$, $|n|$ and
$|r\tau+\ell|^2/\tau_2$, one finds term by term
\be\label{MKEtower}
 \begin{aligned}
 C_s\,\mu^{\delta_s}\,|n|^{2-2s}\,\Phi_{n,s}(\mu,\tau,z)
 &=\frac{\pi^{2s-1}\Gamma(1-s)}{\Gamma(s)}\,y^{s/3}\,
   \mathcal E^{\rm full}_{1-s,\,n^2y}(nz;\tau),\\
 E_{\rm osc}
 &=\frac{\pi^{2s-1}\Gamma(1-s)}{\Gamma(s)}\,y^{s/3}
 \sum_{n\ne0}\mathcal E^{\rm full}_{1-s,\,n^2y}(nz;\tau),
 \end{aligned}
\ee
with no residual constant. The shift $s\mapsto1-s$ comes from the
two-dimensional Poisson summation leading to \eqref{parabolic-expansion},
which lowers the Bessel order by one. Thus the whole expansion reads
\[
 E^{\min}(g;s)=y^{s/3}\Big[\,E^{\rm full}_s(\tau)
 +\frac{\pi^{2s-1}\Gamma(1-s)}{\Gamma(s)}
  \sum_{n\ne0}\mathcal E^{\rm full}_{1-s,\,n^2y}(nz;\tau)\Big]
 +\frac{2\pi\zeta(2s-2)}{s-1}\,y^{\delta_s}:
\]
the massless and the massive parts carry the same power $y^{s/3}$, and the
geometric modulus $y$ fixes the mass $\mu_n=n^2y$ of every member of the tower.
For $y>0$ each term of \eqref{KroneckerEis} is entire in $s$ and the sums
converge uniformly on compact sets, so \eqref{MKEtower} holds for all $s$ as
an identity of meromorphic functions. The poles of $\Gamma(1-s)$ at the
positive integers are cancelled by the factor $1/\Gamma(1-s)$ in the
normalization of $\mathcal E^{\rm full}_{1-s,\mu}$, so the right-hand side is
regular there. The only pole of $E^{\min}$, at
$s=3/2$ with residue $2\pi$, sits in the second constant term. The
simple poles of the two constant terms at $s=1$ cancel. For $\Re s<1$ the parameter $s'=1-s$ lies in the range
$\Re s'>0$ of \cite[Corollary~3.5]{Berg:2019jhh}. That corollary states
the massless limit, which in our normalization reads
\[
 \mathcal E^{\rm full}_{s',\mu'}(z;\tau)\ \longrightarrow\
 \frac{\pi^{s'}}{\Gamma(s')}\,\mathbb E_{s'}(z;\tau)
 \qquad(\mu'\to0^+).
\]
Here $\mathbb E_{s'}$ is the Kronecker--Eisenstein series of
\cite[Eq.~(32)]{Berg:2019jhh}, normalized so that
$\mathbb E_{s'}(0;\tau)=2\xi(2s')E_{s'}(\tau)$; at $z=0$ the limit is
therefore $E^{\rm full}_{s'}(\tau)$. Its proof compares the two
series term by term, which absolute convergence justifies for $\Re s'>1$,
that is, for $\Re s<0$.

The transformation law \eqref{jacobi-law} can be checked directly on
the lattice sum, in agreement with \cite[Corollary~3.5]{Berg:2019jhh}.
Under $\gamma=\left(\begin{smallmatrix}a&b\\c&d\end{smallmatrix}\right)$
one has
\be\label{elliptic-action}
 \tau'=\frac{a\tau+b}{c\tau+d},\qquad z'=\frac{z}{c\tau+d},
 \qquad
 \begin{pmatrix}x_2'\\x_3'\end{pmatrix}
 =\begin{pmatrix}d&c\\b&a\end{pmatrix}
  \begin{pmatrix}x_2\\x_3\end{pmatrix},\qquad \mu'=\mu .
\ee
Reindexing a frequency by
\be\label{mode-action}
 \begin{pmatrix}p'\\r'\end{pmatrix}
 =\begin{pmatrix}a&-b\\-c&d\end{pmatrix}
   \begin{pmatrix}p\\r\end{pmatrix}
\ee
preserves its phase and $|p+r\tau|^2/\tau_2$.
It also preserves the common divisor of the two entries. Each fixed
$n$ sum is consequently invariant. The shift $z\mapsto z+\lambda\tau+\eta$
multiplies the phase $e_n$ by $e^{2\pi in(r\eta-\ell\lambda)}=1$, so
elliptic invariance holds as well.

The Bessel equation gives
\be\label{profile-ode}
 x^2h_{n,s}''+(2-s)xh_{n,s}'-\pi^2n^2x h_{n,s}=0.
\ee
With $u=u_{(\ell,r)}=|r\tau+\ell|^2/\tau_2$ and $e_n$ the phase in
\eqref{Phi-lattice}, one has
$\Delta^{\rm Jac}_{z,0,0}e_n=-2\pi^2n^2u\,e_n$.
Combining this with \eqref{profile-ode} proves
\be\label{scalarG}
 \Delta^{\rm Jac}_{z,0,0}\Phi_{n,s}
   =-\left[2\mu\partial_\mu^2+2(2-s)\partial_\mu\right]\Phi_{n,s},
 \qquad C_{0,0}\Phi_{n,s}=0 .
\ee
The second identity follows directly from \eqref{Jacobi-cubic}: for any
smooth radial profile $H$, one has $C_{0,0}(H(u)e_n)=0$.
This calculation uses $\tau$ derivatives at fixed $z$, as specified
above, and is independent of the radial equation.

For fixed $\mu>0$ and $\tau$ in a compact subset of $\HH$, the Bessel
falloff justifies reindexing, summation, and termwise differentiation in
these formulas. The same holds after summing over $n$. For example, when
$\Re s>3/2$, $h_{n,s}$ is bounded at zero argument and has exponential
decay at large argument. At $\tau_2=t\to\infty$, the $r=0$ terms contribute
at most $O(\sqrt t)$, while the $r\ne0$ terms decay exponentially in
$\sqrt t$ up to polynomial factors. These estimates can be taken after
absolute values, so they apply for every fixed $z$. In the $n$ sum the
weights are summable in this half-plane. Thus the functions have the
polynomial cusp growth required in \eqref{MJdefinition}.

Finally the external power in \eqref{fixedL-decomposition} cannot simply
be dropped from the mass equation. Conjugating the scalar operator gives
\be\label{dressedG}
 \Delta^{\rm Jac}_{z,0,0}E_{\rm osc}
 =-\left[
 2\mu\partial_\mu^2+\frac{2s}{3}\partial_\mu+
 \frac{2s}{3\mu}\left(1-\frac{2s}{3}\right)\right]E_{\rm osc},
 \qquad C_{0,0}E_{\rm osc}=0 .
\ee
We have therefore obtained an index-zero massive Maass--Jacobi form
from the full oscillatory parabolic expansion, with the geometric mass
$\mu=y$. The scalar equation holds already for each Fourier term, with
the same triple $G_j$ for every mode. Since the equation must hold for all
$\tau$, a single term already determines this triple uniquely.
The transformation law \eqref{jacobi-law}, by contrast, is a property of
the full lattice sum $\Phi_{n,s}$ and not of a single term.
The series $\mathcal E^{\rm full}_{1-s,n^2y}(nz;\tau)$ in
\eqref{MKEtower} also satisfies the Maass-type equation
\eqref{massive-Maass-eq}, with order $1-s$ and mass variable $\mu'=n^2y$,
the $\tau$ derivatives holding $x_2,x_3$ fixed. The raw sum $\Phi_{n,s}$
and the dressed summand of \eqref{MKEtower} differ from it by powers of
$\mu$ and satisfy the correspondingly conjugated equations.

The massive Maass equation and the massive Jacobi equation add up to
the Casimir equation \eqref{minCas}. Indeed, for any smooth function $G$
of $(y,\tau,x_2,x_3)$,
\[
 y^{-s/3}(\Delta-\lambda_s)\bigl(y^{s/3}G\bigr)
 =-\frac12\Bigl[\Delta_{\tau,0}+y^2\partial_y^2+2sy\,\partial_y+s(s-1)\Bigr]G
  +y\Bigl[\Delta^{\rm Jac}_{z,0,0}+2y\,\partial_y^2+2s\,\partial_y\Bigr]G ,
\]
with the $\tau$ derivatives taken at fixed $x_2,x_3$. Each bracket
annihilates every member $\mathcal E^{\rm full}_{1-s,\,n^2y}(nz;\tau)$ of the
tower. The first is the massive Maass operator of \eqref{massive-Maass-eq}
at order $1-s$, and the second is $n^2$ times the massive Jacobi
operator of \eqref{primitive-equations} below, both at mass $n^2y$. The
single Laplace equation of $\SL(3)$ thus splits into the massive Maass
equation and the massive Jacobi equation of \cite{Berg:2019jhh}.

\subsection{Primitive projection and the massive Eisenstein family}
\label{sec:primitive}
The tower \eqref{MKEtower} sums over all nonzero elliptic frequencies,
whereas the family \eqref{MJ0} sums over coprime pairs. The two kinds of
series are related, but not by a constant factor. Let us include the
elliptic variable in \eqref{MJ0} and define
\[
 \mathcal E_{s,\mu}(z;\tau)
 =\frac{\pi^s}{\Gamma(s)}\sum_{\gcd(r,\ell)=1}
 \left(\frac{\sqrt{\mu\tau_2}}{|r\tau+\ell|}\right)^{s}
 K_{s}\left(2\pi\sqrt{\frac{\mu}{\tau_2}}\,|r\tau+\ell|\right)
 e^{2\pi i(r\beta-\ell\alpha)},
\]
so that $\mathcal E_{s,\mu}(0;\tau)=\mathcal E_{s,\mu}(\tau)$. This is
half the sum \eqref{MKEseries} restricted to coprime $(r,\ell)$. Every
nonzero pair is uniquely $g$ times a coprime pair with $g\ge1$, and
collecting the common divisor gives
\[
 \mathcal E^{\rm full}_{s,\mu}(z;\tau)
 =2\sum_{g\ge1}g^{-2s}\,\mathcal E_{s,\,g^2\mu}(gz;\tau),
\]
the massive counterpart of $E^{\rm full}_s=2\zeta(2s)E_s$. For positive
mass the full series thus contains the primitive series at all the
masses $g^2\mu$, and the sum over $g$ no longer reduces to a constant
factor. Inserting this relation in \eqref{MKEtower} and collecting the
terms with $N=|n|g$, we obtain the tower in the form quoted in the
introduction,
\[
 E_{\rm osc}
 =\frac{4\pi^{2s-1}\Gamma(1-s)}{\Gamma(s)}\,y^{s/3}
 \sum_{N\ge1}\sigma_{2s-2}(N)\,\mathcal E_{1-s,\,N^2y}(Nz;\tau).
\]
The member $N$ consists of the elliptic frequencies with greatest
common divisor $N$. To recover the
primitive family from the tower
without losing modular covariance, we can select the coprime Fourier
labels before setting $z=0$, since an integral modular transformation
preserves their common divisor. This is the purpose of the primitive
projection. The full lattice is used for the partition
functions in Section~\ref{sec:AB}. The projection is used to extract the specified primitive family.
Throughout this subsection $s$ is the spectral parameter of $E^{\min}$
and
\[
 s'=1-s
\]
is the massive order of the family to be extracted. With $\mu=y$, define
\be\label{primitive-normalization}
 \widehat E_{\rm osc}(g;s)
 =\frac{\Gamma(s)}{2\pi^{s}}\,\mu^{-s/3}E_{\rm osc}(g;s)
 =\frac{\Gamma(s')}{2\pi^{s'}}\sum_{n\ne0}\mathcal E^{\rm full}_{s',\,n^2\mu}(nz;\tau),
\ee
where the second equality is \eqref{MKEtower}.
For $\boldsymbol r=(p,r)\ne(0,0)$, set
\[
 d_{\boldsymbol r}=\gcd(|p|,|r|),\qquad
 \chi_{\boldsymbol r}=e^{2\pi i(px_2+rx_3)},
\]
with $u_{\boldsymbol r}$ as in \eqref{KroneckerEis}.
Collecting the powers in \eqref{KroneckerEis}, the same function is
\be\label{primitive-fourier}
 \widehat E_{\rm osc}(g;s)
 =2\sum_{\boldsymbol r\ne0}\sigma_{2s'}(d_{\boldsymbol r})
       \left(\frac{\mu}{u_{\boldsymbol r}}\right)^{s'/2}
       K_{s'}(2\pi\sqrt{\mu u_{\boldsymbol r}})\chi_{\boldsymbol r}.
\ee
The factor two includes both signs of the original lattice coordinate
$n$. At a primitive frequency only $n=\pm1$ contribute.

Let us retain these primitive frequencies. For a smooth function with
zero elliptic average,
\[
 F=\sum_{\boldsymbol r\ne0}F_{\boldsymbol r}\chi_{\boldsymbol r},
\]
define
\be\label{primitive-projector}
 \begin{aligned}
 \Pi_{\rm prim}F
   &=\sum_{d_{\boldsymbol r}=1}F_{\boldsymbol r}\chi_{\boldsymbol r}
     =\sum_{d\ge1}\mathfrak m(d)A_dF,\\
 A_dF(z)&=\frac1{d^2}\sum_{a,b=0}^{d-1}
          F\left(z+\frac{a\tau+b}{d}\right),
 \end{aligned}
\ee
where $\mathfrak m$ is the M\"obius function. The average $A_d$ retains
exactly those characters for which $d\mid p$ and $d\mid r$.
Thus $\sum_{d\mid d_{\boldsymbol r}}\mathfrak m(d)$ is one for primitive
frequencies and zero otherwise. Smooth Fourier decay justifies the
torsion sum: the zero-average condition excludes its constant mode.
The projector is independent of the mass and spectral parameter.
The integral Levi action \eqref{mode-action} preserves the gcd, so this
projection respects the discrete index-zero Jacobi symmetry.

A few cases show how the projection works without evaluating any
Bessel functions:
\begin{center}
\begin{tabular}{c|c|c|c}
$(p,r)$ & $d_{\boldsymbol r}$ &
$\sum_{d\mid d_{\boldsymbol r}}\mathfrak m(d)$ &
$\Pi_{\rm prim}\chi_{\boldsymbol r}$\\ \hline
$(1,0)$ & $1$ & $1$ & $\chi_{(1,0)}$\\
$(0,4)$ & $4$ & $1-1+0=0$ & $0$\\
$(-2,3)$ & $1$ & $1$ & $\chi_{(-2,3)}$\\
$(2,4)$ & $2$ & $1-1=0$ & $0$\\
$(6,12)$ & $6$ & $1-1-1+1=0$ & $0$
\end{tabular}
\end{center}
The selection is exact for every positive mass, and it is more
restrictive than keeping the terms $n=\pm1$ of
\eqref{primitive-normalization}. A frequency such
as $(-2,3)$ can only come from $n=\pm1$, since $n$ must divide both
entries. Its coefficient in \eqref{primitive-fourier}, with the Bessel
profile removed, is $2$. The frequency $(2,4)$ receives contributions
from $n=\pm1$ and from $n=\pm2$, with coefficient $2(1+2^{2s'})$; at
$s'=1$ this is $10=2+8$. Keeping only $n=\pm1$ would leave the
coefficient $2$ at $(2,4)$, whereas the projection removes this
frequency altogether.

In general, the elliptic frequencies of the $n$-th term in
\eqref{primitive-normalization} are $n\cdot(\ell,r)$, so the projector
retains only $n=\pm1$ and coprime $(r,\ell)$, and the two signs of $n$
contribute equally. We therefore obtain
\be\label{primitive-extraction}
 \begin{aligned}
 \mathcal E_{s',\mu}(z;\tau)
   &=\frac{\pi^{s'}}{2\Gamma(s')}
          \Pi_{\rm prim}\widehat E_{\rm osc}(g;s),\\
 \mathcal E_{s',\mu}(\tau)
   &=\mathcal E_{s',\mu}(0;\tau).
 \end{aligned}
\ee
In words: the primitive projection retains the member $N=1$ of the
tower, which is the massive Eisenstein series at $(s',\mu)$ with its
elliptic variable, and at $z=0$ it is the primitive massive Eisenstein
series \eqref{MJ0}.
The projection is applied before setting $z=0$, since it selects the
elliptic Fourier labels. For $\mu>0$, Bessel falloff gives local uniform
convergence with derivatives and in the spectral parameter. The
normalized identity therefore continues from $\Re s>3/2$ to all
massive orders, with apparent singularities in
\eqref{primitive-normalization} understood by continuation.

The radial-profile argument proving \eqref{scalarG} also applies after
primitive projection. Together with the Bessel equation it gives
\be\label{primitive-equations}
 C_{0,0}\mathcal E_{s',\mu}=0,\qquad
 \Delta^{\rm Jac}_{z,0,0}\mathcal E_{s',\mu}
 =-\left[2\mu\partial_\mu^2+2(1-s')\partial_\mu\right]
       \mathcal E_{s',\mu}.
\ee
This is the scalar mass equation for the normalized Bessel profile of
\eqref{primitive-fourier}.
Relative to the profile in \eqref{scalarG}, it contains an additional
factor $\mu^{s'}$. Conjugating by this factor changes the
first-derivative coefficient.
For $t=\tau_2\to\infty$, the $r=0$ primitive terms have only $p=\pm1$
and grow at most as $t^{\max(\Re s',0)}(1+\log t)$. The logarithm is
needed only at $s'=0$.
The $r\ne0$ terms are bounded by a polynomial in $t$ times
$e^{-c\sqrt t}$ for some $c>0$ at fixed $\mu$ and $s'$.
These bounds follow from the small- and large-argument Bessel estimates
and give polynomial cusp growth at every fixed massive order.
Thus \eqref{primitive-extraction} defines a massive Jacobi family
before evaluation at the elliptic origin.

The extraction also retains the joint bulk Casimir equations after the
radial factor is restored. Define
\be\label{primitive-joint-lift}
 F_{s'}(g)=\mu^{s/3}\mathcal E_{s',\mu}(z;\tau)
 =\frac{\pi^{s'-s}\Gamma(s)}{4\Gamma(s')}
       \Pi_{\rm prim}E_{\rm osc}(g;s),\qquad s=1-s'.
\ee
Both bulk Casimirs preserve each elliptic Fourier character and hence
commute with $\Pi_{\rm prim}$. The multiplier in the second expression
is independent of the geometric coordinates. The parent eigenvalue
equations \cite{Pioline:2009qt} therefore imply
\be\label{primitive-joint-Casimirs}
 C_2F_{s'}=\frac23s(2s-3)F_{s'},\qquad
 C_3F_{s'}=-\frac2{27}s(2s-3)(4s-3)F_{s'}.
\ee
For every $\mu>0$, these identities extend in the spectral parameter
by the convergent Bessel sum; apparent singularities in
\eqref{primitive-joint-lift} are understood by continuation.
They give a joint differential-equation lift on the selected parabolic
coordinate space. They do not imply scalar automorphy on the full
$\SL(3,\Z)$ quotient, since transformations that change the parabolic
need not preserve its primitive projector. At $s'=1$ both bulk
eigenvalues vanish. At other orders the bulk cubic eigenvalue generally
differs from the zero Jacobi cubic eigenvalue in
\eqref{primitive-equations}, as discussed in Appendix~\ref{app:C3}.

At massive order $s'=1$, the parent parameter is $s=0$.
The factor $1/\Gamma(s)$ in \eqref{KroneckerEis} makes
$E_{\rm osc}(g;0)=0$. Using $\Gamma(s)\sim1/s$ in
\eqref{primitive-normalization}, we obtain
\be\label{primitive-order-one}
 \mathcal E_{1,\mu}(\tau)
 =\frac{\pi}{4}\left[
   \Pi_{\rm prim}
   \left.\partial_{s}E_{\rm osc}(g;s)\right|_{s=0}
   \right]_{z=0}.
\ee
This specialization holds for every $\mu>0$.
The extracted family has the finite-mass modular Fourier coefficients
\eqref{MJ0-fourier}. It is obtained from the full elliptic expansion,
followed by projection and evaluation. Section~\ref{sec:qray} compares
this operation with taking a Fourier coefficient of the original parent,
and Section~\ref{sec:pray} rewrites it as a Poincar\'e series of one
such coefficient.

\section{The Heisenberg Fourier channels}
\label{section:generalFourierexpansion}
The parabolic expansion makes modular covariance visible by keeping
the two elliptic frequencies together. Another useful question is how
the same function decomposes under the full Heisenberg group $N$. Its
non-abelian Fourier expansion, \eqref{Heisenberg-expansion} below,
separates an abelian part, carried by the characters of $N$, from the
sectors of nonzero central charge, carried by its infinite-dimensional
representations. In the abelian part it isolates a massless $\SL(2)$
coefficient and a channel with a mass in its Bessel argument; the
non-abelian part consists of exact Schr\"odinger wavefunctions whose
localization can be studied directly. We state the expansion and give
these functions here; Appendix~\ref{app:Heisenberg} derives the general
expansion, the coefficients from the lattice sum, and the Fourier
transform between the two polarizations.

\subsection{The non-abelian Fourier expansion}
\label{sec:H-coordinates}
The full upper-triangular unipotent group $N$ has multiplication law
\[
 N(a,b,c)N(x_1,x_2,x_3)=N(x_1+a,x_2+b,x_3+c+ax_2),
\]
so its integral points act on the coordinates of \eqref{gJac} by
\be\label{MatrixHeisenbergAction}
 x_1\mapsto x_1+a,\qquad x_2\mapsto x_2+b,\qquad
 x_3\mapsto x_3+c+a x_2,\qquad a,b,c\in\Z .
\ee
Any smooth function invariant under this action, and $E^{\min}$ in
particular, has the non-abelian Fourier expansion
\begin{align}\label{Heisenberg-expansion}
 E^{\min}(g;s)&=\sum_{(p,q)\in\Z^2}\Psi_{p,q}(y,\tau_2;s)\,
   e^{2\pi i(px_2+qx_1)}\nonumber\\
 &\quad+\sum_{k\in\Z\setminus\{0\}}\ \sum_{\ell=0}^{|k|-1}\
   \sum_{n\in\Z+\ell/|k|}
   W_{k,\ell}(y,\tau_2,x_2-n;s)\,e^{2\pi ikx_1(x_2-n)}\,e^{-2\pi ikx_3},
\end{align}
the analogue of \cite[Eq.~(3.36)]{Pioline:2009qt} in the matrix
coordinates. Appendix~\ref{app:Heisenberg} derives it for an arbitrary
function on $N(\Z)\backslash N(\R)$; here we describe its two parts.

The first line is the abelian part. It collects the characters of $N$,
all of which are trivial on the center $Z=[N,N]=\{N(0,0,c)\}$ and so
factor through $N/Z\cong\R^2$. Its coefficients are the ordinary Fourier
coefficients
\[
 \Psi_{p,q}(y,\tau_2;s)=\int_{[0,1]^3}E^{\min}(g;s)\,
 e^{-2\pi i(px_2+qx_1)}\,d^3x ,
\]
the abelian coefficients. We call $\Psi_{0,q}$ with $q\ne0$ the
\emph{electric channel} and $\Psi_{p,0}$ with $p\ne0$ the \emph{magnetic channel};
$\Psi_{0,0}$ is the constant term along $N$. The names come from the
reading of $\SL(3)/\SO(3)$ as a universal subspace of the
hypermultiplet moduli space in
\cite[Sections~1 and~2.1]{Pioline:2009qt}, in which $x_1=\tau_1$ and $x_2$ are
the Wilson lines of an electric vector field and of its magnetic dual,
and the center shifts the NUT scalar. On the abelian part, shifts of
$x_1$ and of $x_2$ act diagonally together. In the sectors of nonzero
central charge they do not commute, and the two polarizations described
below diagonalize one or the other. The names refer to this structure
of $N$, not to a gauge field of the three-torus picture of
Section~\ref{sec:connections}. The two channels behave quite
differently, as the next two subsections show.

The second line is the non-abelian part. Expanding along the center,
which acts by integer shifts of $x_3$ alone, gives
\[
 E^{\min}=\sum_{k\in\Z}E_k,\qquad
 E_k=\int_0^1E^{\min}(x_1,x_2,x_3+c)\,e^{2\pi ikc}\,dc
    =C_k(y,\tau_2,x_1,x_2;s)\,e^{-2\pi ikx_3},
\]
and we call $k$ the central charge of the sector $E_k$. The sector $E_0$
is the abelian part. For $k\ne0$ the invariance of $E_k$ under
\eqref{MatrixHeisenbergAction} reads
\[
 C_k(x_1+a,x_2+b)=e^{2\pi ikax_2}\,C_k(x_1,x_2),\qquad a,b\in\Z ,
\]
so $C_k$ is periodic in $x_2$ but only quasi-periodic in $x_1$. Hence
$E_k$ has no expansion in characters of $N$, as a nontrivial character
of $Z$ does not extend to a character of $N$. Instead $E_k$ is a sum of vectors in the
infinite-dimensional representation of $N(\R)$ with central character
$e^{-2\pi ikx_3}$, one for each class $\ell$ modulo $|k|$, and
\eqref{Heisenberg-expansion} writes each of them in the Schr\"odinger
model, as a function $W_{k,\ell}$ of the single variable $\xi=x_2-n$
\cite[Section~3.4]{Pioline:2009qt}. We call this the
\emph{Schr\"odinger polarization}; it is the Fourier expansion of the
sector along the abelian subgroup $U_{1,2}=\{N(x_1,0,x_3)\}$. The same
sector can equally be expanded along $U_{2,1}$, which gives the
\emph{parabolic polarization}
\[
 E_k=\sum_{\ell'=0}^{|k|-1}\ \sum_{p\in\ell'+|k|\Z}
 \widetilde W_{k,\ell'}\Bigl(y,\tau_2,x_1-\frac pk;s\Bigr)\,
 e^{2\pi i(px_2-kx_3)} ,
\]
the analogue of \cite[Eq.~(3.39)]{Pioline:2009qt}. Its phases are the
characters $e^{2\pi i(px_2+rx_3)}$ of \eqref{KroneckerEis} with $r=-k$:
it is the part of the parabolic expansion with $x_3$-frequency $-k$, and
the quasi-periodicity in $x_1$ says that its coefficients depend on
$\tau_1$ only through $\tau_1-p/k$. The two polarizations are related
by a Fourier transform in the continuous variable together with a finite
Fourier transform of order $|k|$ in the class label,
\eqref{H-polarization-change}, the analogue of
\cite[Eq.~(3.40)]{Pioline:2009qt}; the abelian coefficients are the same
in both. Appendix~\ref{app:H-polarizations} derives both forms and the
transform between them from the quasi-periodicity alone.

In short, the $x_2$-frequency $p$ is common to both expansions; the
$x_3$-frequency $r$ of the parabolic expansion is minus the central
charge, $r=-k$; and the $x_1$-frequency $q$, which the parabolic
expansion leaves unresolved, exists only in the sector $k=0$.

The Levi action distinguishes $N$ from the abelian radical $U_{2,1}$.
The latter is normalized by the Levi $\SL(2)$; $N$ is not.
In particular, the modular generator $S$ sends the parabolic frequency
$(p,r)$ to $(r,-p)$ by \eqref{mode-action}, so it sends each frequency
$(p,-k)$ of the sector of central charge $k$ to $(-k,-p)$, whose central
charge is $p$. Summing over $p$, the Levi action spreads one sector over
all central charges: it mixes the central-charge sectors while
preserving the full frequency lattice of \eqref{KroneckerEis}.

For this Heisenberg group one sometimes uses the symmetric coordinate
$\sigma=2x_3-x_1x_2$, with central period two. Its integral action is
\be\label{symmetric-action}
 \sigma\mapsto \sigma+2c+a x_2-b x_1-ab .
\ee
The extra term $-ab$ is part of the discrete coordinate conversion.
We use the matrix action \eqref{MatrixHeisenbergAction} throughout,
so that the Fourier phases and the differential operator share one
convention.

\subsection{The electric channel: the ordinary \texorpdfstring{$\SL(2)$}{SL(2)} coefficient}
\label{sec:qray}
By \eqref{Heisenberg-expansion}, $\Psi_{0,q}$ is the $q$-th Fourier
coefficient in $x_1=\tau_1$ of the constant term along $U_{2,1}$, the
first two terms of \eqref{parabolic-expansion}. The second of these is
independent of $\tau_1$, so for $q\ne0$ only $y^{s/3}E^{\rm full}_s(\tau)$
contributes, and \eqref{SL2fourier} gives
\be\label{qraymatch}
 \Psi_{0,q}(y,\tau_2;s)=2\zeta(2s)y^{s/3}f_q^{(0)}(\tau_2).
\ee
Equivalently, in the PP normalization,
\be\label{Cdivisor}
 \Psi_{0,q}
 =\frac{2\pi^s(2\pi)^{s-1/2}}{\Gamma(s)}
 (y^{1/3}\tau_2)^s\sigma^{\pm}_{2s-1}(q)
 \mathcal K_{s-1/2}(2\pi|q|\tau_2).
\ee
The identity
$\sigma^{\pm}_{2s-1}(q)=2|q|^{2s-1}\sigma_{1-2s}(|q|)$
makes the equality with \eqref{qraymatch} explicit.
Thus the constant of proportionality is $2\zeta(2s)$,
independent of $q$. Appendix~\ref{app:H-Emin} obtains \eqref{Cdivisor}
directly from the lattice sum, with the measure $\sigma^{\pm}_{2s-1}(q)$ coming
from the signed divisors of $q$.

The operator $\Delta$ commutes with left translations and hence with
each of the Fourier projections above, so every coefficient satisfies
the Casimir equation \eqref{minCas} reduced to its own variables. For
$\Psi_{0,q}$ this reads
\be\label{qray-pde}
 \left[\frac32y^2\partial_y^2+\frac12\tau_2^2\partial_{\tau_2}^2
       -2\pi^2q^2\tau_2^2\right]\Psi_{0,q}
 =\lambda_s\Psi_{0,q}.
\ee

After removing $y^{s/3}$, this channel is independent of $y$: it is
exactly the massless coefficient \eqref{sl2coeff}. To obtain the
finite-mass coefficient \eqref{MJ0-fourier}, we instead project the
elliptic frequencies as in Section~\ref{sec:primitive}, set $z=0$, and
then Fourier expand in $\tau_1$. The order of these operations matters.

\subsection{The magnetic channel: a scalar massive equation}
\label{sec:pray}
The mass enters the Bessel argument in the second abelian channel.
Setting $r=0$ in \eqref{KroneckerEis} gives
\be\label{pray-exact}
 \Psi_{p,0}(y,\tau_2;s)
 =C_s y^{\delta_s}\sigma^{\pm}_{2-2s}(p)
    \mathcal K_{1-s}(2\pi|p|\sqrt{y/\tau_2}),\qquad p\ne0 .
\ee
It is independent of $\tau_1$, so the generic abelian Fourier coefficients
with both $p\ne0$ and $q\ne0$ vanish in this degenerate series.
Appendix~\ref{app:H-Emin} recovers \eqref{pray-exact} along $N$ by two
successive Poisson summations, in $m_1$ and then in $m_2$, and confirms
that no coefficient with $pq\ne0$ occurs. The vanishing of these generic
coefficients reflects the fact that $E^{\min}$ belongs to a minimal
automorphic representation, whose Fourier expansion is determined by
maximally degenerate Whittaker coefficients \cite{GKP,AGKLP}.
The reduced Casimir equation, obtained as in Section~\ref{sec:qray}, is
\be\label{pray-pde}
 \left[\frac32y^2\partial_y^2+\frac12\tau_2^2\partial_{\tau_2}^2
       -\frac{2\pi^2p^2y}{\tau_2}\right]\Psi_{p,0}
 =\lambda_s\Psi_{p,0}.
\ee
In ordinary Bessel notation the exact coefficient is
\be\label{pray-ordinary}
 \Psi_{p,0}
 =C_s(2\pi|p|)^{s-1}\sigma^{\pm}_{2-2s}(p)\,
   y^{1/2-s/6}\tau_2^{(1-s)/2}
   K_{1-s}(2\pi|p|\sqrt{y/\tau_2}).
\ee
In particular the factor $|p|^{s-1}$ belongs to the normalization.
The corresponding separated exponents are
\be\label{pray-branch}
 \alpha=\frac12-\frac{s}{6},\qquad \beta=\frac{1-s}{2},\qquad
 \nu=1-s,\qquad 3\alpha-\beta=1 .
\ee
Here $3\alpha-\beta=1$ is the condition under which the ansatz
\[
 y^\alpha\tau_2^\beta K_\nu\bigl(2\pi|p|\sqrt{y/\tau_2}\bigr)
\]
reduces \eqref{pray-pde} to the modified Bessel equation in the variable
$2\pi|p|\sqrt{y/\tau_2}$. The order is then fixed by
\[
 \nu^2=2\lambda_s-3\alpha(\alpha-1)-\beta(\beta-1),
\]
the analogue for the magnetic channel of \eqref{qray-indexlink}.
The argument can be written as $2\pi\sqrt{\mu_{\rm eff}/\tau_2}$, where
\be\label{mu-identification}
 \mu_{\rm eff}=p^2y=p^2\mu .
\ee
This is a mode-dependent effective mass; the geometric mass remains
$\mu=y$.

There is a scalar massive Jacobi equation already at the level of this
mode. Writing
\[
 H_p=\mathcal K_{1-s}(2\pi|p|\sqrt{\mu/\tau_2})e^{2\pi ipx_2},
\]
\eqref{profile-ode} gives
\be\label{pray-Jacobi-eq}
 \Delta^{\rm Jac}_{z,0,0}H_p
 =-\left[2\mu\partial_\mu^2+2(2-s)\partial_\mu\right]H_p .
\ee
Multiplying by $\mu^{\delta_s}$ gives exactly the scalar operator
in \eqref{dressedG}. A single $p$-mode is not a modular form; the
fixed-$n$ sums in \eqref{Phi-lattice} supply its modular orbit.

For $p=\pm1$ this modular orbit is the primitive family itself, which
gives a second description of the extraction of
Section~\ref{sec:primitive}. Let $\sigma^{(1-s)}_\mu$ denote the seed
$\sigma_\mu$ of \eqref{Poinc0} at order $1-s$. Comparing it with
\eqref{pray-ordinary} at $p=1$, where $\sigma^{\pm}_{2-2s}(1)=2$, gives
\[
 \sigma^{(1-s)}_\mu(t)
 =\frac{\pi^{1-2s}\,\Gamma(s)}{2\,\Gamma(1-s)}\,\mu^{-s/3}\,
   \Psi_{1,0}(\mu,t;s),\qquad \mu=y .
\]
The seed of the primitive massive Eisenstein series is therefore the
abelian Fourier coefficient $\Psi_{1,0}$ of $E^{\min}$, up to a factor
that does not depend on $\tau$. Summing over
$\Gamma_\infty\backslash\SL(2,\Z)$ as in \eqref{Poinc0}, we obtain
\[
 \mathcal E_{1-s,\mu}(\tau)
 =\frac{\pi^{1-2s}\,\Gamma(s)}{2\,\Gamma(1-s)}\,\mu^{-s/3}
   \sum_{\gamma\in\Gamma_\infty\backslash\SL(2,\Z)}
   \Psi_{1,0}(\mu,\Im\gamma\tau;s) .
\]
For $\mu>0$ the Bessel function in $\Psi_{1,0}$ decays exponentially as
$\Im\gamma\tau\to0$, so the sum converges for every $s$, and the
identity holds by continuation as in \eqref{primitive-extraction}. The
two descriptions agree term by term. The coefficient $\Psi_{1,0}$ is
also the coefficient of $E_{\rm osc}$ at the frequency $(p,r)=(1,0)$,
and the orbit of this frequency under the Levi action
\eqref{mode-action} is the set of primitive frequencies. The Poincar\'e
series is therefore the primitive projection
\eqref{primitive-extraction} at $z=0$, written as a sum over the
modular orbit. A coset of $\Gamma_\infty$ contains both signs of a
primitive frequency, which accounts for the factor two between the
prefactor here and that of \eqref{primitive-joint-lift}.

This is the precise sense in which the massive Eisenstein series occurs
among the Fourier coefficients of an automorphic form on $\SL(3,\R)$,
as conjectured in \cite[Section~6]{MassiveThetaLifts}. It is not a
single coefficient, since no single coefficient is modular. It is the
Poincar\'e series of one.

\subsection{Nonzero central charge and the exact wavefunctions}
\label{sec:fixedk}
For nonzero central charge, the remaining parabolic frequencies can be
repackaged as Schr\"odinger wavefunctions. We give the exact functions
and their reduced equation before taking a controlled Gaussian limit.
The group action fixed above determines which invariances these
wavefunctions retain.
Let $J_k$ denote the part of \eqref{KroneckerEis} with $r=-k$, including
its phase $e^{-2\pi ikx_3}$. By Section~\ref{sec:H-coordinates} this is
the sector $E_k$ of central charge $k$ in the parabolic polarization.
Its coefficient at $(p,-k)$ depends on $\tau_1$ only through
\[
 |p-k\tau|^2=k^2\bigl((\tau_1-p/k)^2+\tau_2^2\bigr),
\]
and on $p$ otherwise only through $\gcd(|p|,|k|)$, hence only through
the class of $p$ modulo $|k|$. Grouping the sum over $p$ by this class and applying
Poisson summation within each class converts it into a sum over
$n\in\Z+\ell/|k|$ with the phase $e^{2\pi ikx_1(x_2-n)}$; the new
coefficient is the Fourier transform \eqref{H-polarization-change} of
the old one. This is the Schr\"odinger polarization,
\be\label{fixedk-NA}
 J_k=\sum_{\ell=0}^{|k|-1}\ \sum_{n\in\Z+\ell/|k|}
 W_{k,\ell}(y,\tau_2,\xi;s)
 e^{2\pi ikx_1(x_2-n)}e^{-2\pi ikx_3},
 \qquad \xi=x_2-n,\quad k\ne0 .
\ee
This is invariant under \eqref{MatrixHeisenbergAction}. The $b$ shift
is absorbed by $n\mapsto n+b$; the $a$ shift leaves
$e^{-2\pi ikan}=1$ since $kn\in\Z$; and the central shift is integral.
The Levi transformation mixes these sectors, as shown in
Section~\ref{sec:H-coordinates}.

Acting on a term in \eqref{fixedk-NA} with \eqref{LB} gives the exact
reduced equation
\be\label{NApde}
 \left[\frac32y^2\partial_y^2+\frac12\tau_2^2\partial_{\tau_2}^2
       +\frac{y}{2\tau_2}\partial_\xi^2
       -2\pi^2k^2\tau_2^2\xi^2-2\pi^2k^2y\tau_2\right]W_{k,\ell}
 =\lambda_sW_{k,\ell}.
\ee
All dependence on $x_1$ and $n$ cancels from the operator.
The wavefunction is that of \cite[Eqs.~(3.41), (B.17)]{Pioline:2009qt},
up to the printed-form differences recorded in Appendix~\ref{app:H-Emin}:
\be\label{explicit-NA}
 W_{k,\ell}
 =\frac{2\pi^s(2\pi)^{s-1/2}}{\Gamma(s)}
  \sigma^{\pm}_{2s-1}(k,\ell)(y^{1/3}\tau_2)^s
  \mathcal K_{s-1/2}
   \left(2\pi|k|\tau_2\sqrt{\xi^2+y/\tau_2}\right).
\ee
Appendix~\ref{app:H-Emin} derives both its normalization and its measure
directly from the lattice sum \eqref{EminDef}, by Poisson summation in
$m_1$ alone. The signed divisors of $\gcd(|k|,\ell)$ there produce
$\sigma^{\pm}_{2s-1}(k,\ell)$. Appendix~\ref{app:H-Emin-parabolic} obtains the same
function from \eqref{KroneckerEis} by a change of polarization.

The exact wavefunction has a controlled Gaussian limit. Set
\[
 X=2\pi|k|\sqrt{y\tau_2},\qquad
 \varepsilon=\frac{\tau_2\xi^2}{y}.
\]
For fixed $s$, $X\gg1$, $\varepsilon\ll1$, and $X\varepsilon^2\ll1$,
the large-argument Bessel expansion gives
\be\label{Psi0}
 \frac{W_{k,\ell}(y,\tau_2,\xi;s)}
      {W_{k,\ell}(y,\tau_2,0;s)}
 =
 \exp\left[-\frac{\pi|k|\tau_2^{3/2}}{\sqrt y}\xi^2\right]
 \left[1+O(\varepsilon)+O(X\varepsilon^2)\right].
\ee
The ratio is understood where the denominator is nonzero. For real
$s>0$ this is automatic, since $\mathcal K_{s-1/2}$ is positive on the
positive axis and the prefactor in \eqref{explicit-NA} does not vanish;
at a nonpositive integer $s$ the factor $1/\Gamma(s)$ in
\eqref{explicit-NA} vanishes identically, and the ratio is defined by
cancelling it, equivalently by continuation in $s$. The leading
correction is $-\tfrac{s}{2}\varepsilon$, from the power prefactor of
the Bessel asymptotics, followed by $+\tfrac18X\varepsilon^2$. The
$O(X^{-1})$ corrections of the Bessel asymptotics cancel in the ratio at
order $\varepsilon^0$ and enter only at order $\varepsilon/X$, which is
covered by $O(\varepsilon)$.
The normalization at $\xi=0$ is the exact
value of \eqref{explicit-NA}, with Bessel order $s-1/2$.

\section{Connections with partition functions and limit formulas}
\label{sec:connections}
The lattice sums of Section~\ref{sec:massive-content} are spectral sums
over a torus, and sums of this kind also compute one-loop partition
functions. In this section we make three such connections: with the
massive scalar partition functions of Aggarwal and Barnich
(Section~\ref{sec:AB}), with the Kronecker limit formula at the pole
$s=3/2$ (Section~\ref{sec:KLF}), and with massless Dirac determinants on
a three-torus (Sections~\ref{sec:CRS} and~\ref{sec:CRS-determinants}).
We begin with the heat trace of the elliptic torus
\eqref{elliptic-torus-geometry}, since its Poisson dual is the winding
sum that enters the first of these comparisons.

\begin{figure}[!htbp]
\centering
\includegraphics[width=.86\linewidth]{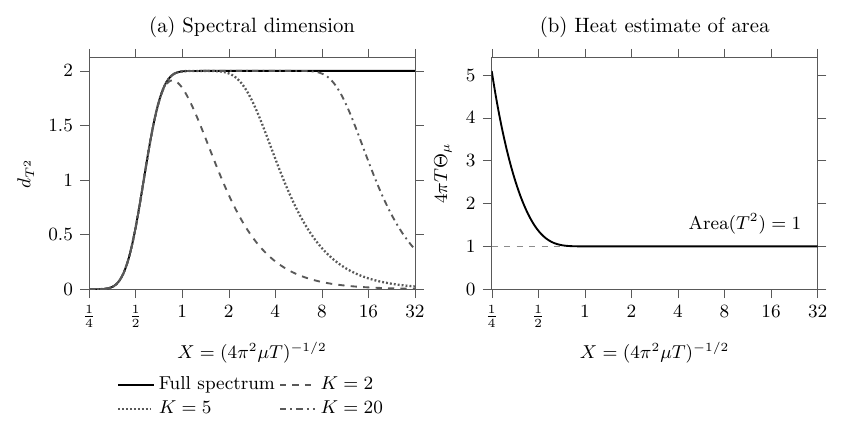}
\caption{Heat resolution of the elliptic torus at $\mu=y=1$, $\tau=i$.
The full spectrum gives $d_{T^2}\to2$ and
$4\pi T\Theta_\mu\to\operatorname{Area}(T^2)=1/\mu$ as the resolution
$X=(4\pi^2\mu T)^{-1/2}$ increases. A finite cutoff
$u_{\boldsymbol r}\le K^2$ has a limited resolution window and ultimately
gives $d_{T^2}\to0$. The plot probes the fixed-$\mu$ torus in moduli
space.}
\label{fig:KK-heat}
\end{figure}

A KK decomposition is a spectral construction: expanding a field on a
product with a compact manifold in Laplace eigenfunctions turns each
eigenvalue $\lambda_j$ into a contribution to the squared mass
$M^2+\lambda_j$ of a lower-dimensional field. Keeping finitely many
modes gives a finite spectral approximation. This is a finite-resolution
version of ``hearing the shape of a drum'' \cite{Kac}: the modes
constrain geometry, while the short-time heat asymptotics require an
unbounded spectrum. Figure~\ref{fig:KK-heat} illustrates this
distinction for the elliptic torus.

Fix $\mu=y>0$ and $\tau$, and let $u_{\boldsymbol r}$ be as in
\eqref{KroneckerEis}. The positive torus Laplacian is
$-2\Delta_z$ in our normalization, and its heat trace is
\be\label{KK-heat-theta}
 \Theta_\mu(T;\tau)=\sum_{(p,r)\in\Z^2}e^{-4\pi^2\mu Tu_{\boldsymbol r}},
 \qquad
 d_{T^2}(T)=-2\frac{d\log\Theta_\mu(T;\tau)}{d\log T},\qquad T>0.
\ee
This positive-definite lattice theta function includes the constant
mode and all nonprimitive frequencies. Poisson summation gives
$\Theta_\mu\sim(4\pi\mu T)^{-1}$ as $T\to0^+$, revealing the
two-dimensional Weyl law and area $1/\mu$. A finite sum instead tends
to its number of retained states, so its logarithmic slope tends to
zero. The full trace also tends to one at long heat times, where only
the constant mode survives. This tells us what information is carried by the compact slice: its
area and its two-dimensional spectrum. The mass coordinate $\mu$ is
held fixed in this calculation. Primitive projection would remove
frequencies from this spectrum and would give a different trace.

To connect this heat description with partition functions, use the
Riemann theta convention of Aggarwal--Barnich \cite[Appendix~A]{AggarwalBarnich}:
\be\label{KK-theta-convention}
 \vartheta_k(0\mid iB)=\sum_{n\in\Z^k}e^{-\pi n^TBn},\qquad
 \Theta_\mu(T;\tau)=\vartheta_2(0\mid4\pi i\mu T A_\tau),\qquad
 A_\tau=\frac1{\tau_2}
 \begin{pmatrix}1&\tau_1\\\tau_1&|\tau|^2\end{pmatrix}.
\ee
Here $B$ is positive definite.\footnote{We retain Aggarwal--Barnich's
Riemann-theta terminology; an identification with a Siegel--Narain
construction would require specifying its lattice data.}
To see explicitly which states this heat trace counts, take
$\tau=i$ and write $a=4\pi^2\mu T$. The first few shells are
\[
 \Theta_\mu(T;i)=1+4e^{-a}+4e^{-2a}+4e^{-4a}+8e^{-5a}+\cdots.
\]
The integers count the vectors with $p^2+r^2=1,2,4,5$. The shell at
$4$ consists of nonprimitive vectors, so it also illustrates why this
trace uses the full lattice.

The shell expansion counts states before any proper-time integration.
To obtain the massive Bessel profile, we use the Poisson-dual winding
kernel and integrate it against the mass factor. The next subsection
performs this step and fixes its normalization. The heat plot concerns
the torus in moduli space; the scalar partition function concerns a
physical spacetime torus. Their quadratic forms can be compared without
identifying the two physical problems.
\FloatBarrier

\subsection{Comparison with Aggarwal--Barnich}
\label{sec:AB}
Aggarwal and Barnich \cite{AggarwalBarnich} study a free massive scalar
on $\R^{d-q}\times T^{q+1}$, where the torus includes Euclidean time.
After removing the zero winding orbit and suppressing overall volume
constants, their proper-time expression \cite[Eq.~(4.1)]{AggarwalBarnich}
reads, in terms of $T=1/(4\pi t)$ with $t$ their proper time,
\be\label{AB-worldline}
 \log Z\ \propto\
 \int_0^\infty\frac{dT}{T}\,T^{-(d+1)/2}e^{-M^2T}
 \sum_{n\in\Z^{q+1}\setminus\{0\}}
      \exp\left[-\frac{|n|_{\hat g}^2}{4T}\right],
\ee
where $\hat g$ is a unit-volume torus metric and $M$ is the
volume-rescaled physical mass. In the convention
\eqref{KK-theta-convention}, the winding sum is
$\vartheta_{q+1}(0\mid i\hat g/(4\pi T))-1$; the subtraction removes
the zero winding orbit. For $q=1$ and $\hat g=A_\tau$, it is exactly
$\Theta_\mu((16\pi^2\mu T)^{-1};\tau)-1$.
Thus the theta function reappears with inverse heat time, as required
by Poisson summation. The integral
\be\label{T-integral}
 \int_0^\infty T^{-s-1}e^{-aT-b/T}\,dT
   =2(a/b)^{s/2}K_s(2\sqrt{ab}),\qquad a,b>0 ,
\ee
fixes both the Bessel order and its prefactor. For $q=1$, set
$u=|n_1+n_2\tau|^2/\tau_2$ and substitute $a=M^2$, $b=u/4$.
Each nonzero winding vector then contributes
\[
 2\Bigl(\frac{4M^2}{u}\Bigr)^{s/2}K_s(M\sqrt u),\qquad s=\frac{d+1}{2}.
\]
This is the promised passage from the heat kernel to a massive lattice
sum. The parameter dictionary is $\mu_{\rm AB}=M^2/(4\pi^2)=\rho_L^2$
\cite[Eqs.~(4.13)--(4.16)]{AggarwalBarnich}, where $\rho_L=M/(2\pi)$ is
the rescaled mass of \cite[Eq.~(3.7)]{AggarwalBarnich}.
Thus, up to the overall physical normalization, the partition function
is the full-lattice version of \eqref{MJ0}.

To make the arithmetic statement exact, note that this full-lattice
sum is the series \eqref{MKEseries} at $z=0$,
\be\label{AB-q1-sum}
 \mathcal E^{\rm full}_{s,\mu}(0;\tau)=\frac{2\pi^s}{\Gamma(s)}
 \sum_{(m,n)\ne(0,0)}
 \left(\frac{\sqrt{\mu\tau_2}}{|m\tau+n|}\right)^s
 K_s\left(2\pi\sqrt{\frac{\mu}{\tau_2}}|m\tau+n|\right).
\ee
Every nonzero vector is uniquely $g$ times a primitive vector with
$g>0$. Since the summand at $g(m,n)$ equals $g^{-2s}$ times the
primitive summand at mass $g^2\mu$, we obtain
\be\label{AB-tower}
 \mathcal E^{\rm full}_{s,\mu}(0;\tau)
       =2\sum_{g\ge1}g^{-2s}\mathcal E_{s,g^2\mu}(\tau),
\ee
the case $z=0$ of the relation in Section~\ref{sec:primitive}.
For positive mass this is a rescaled-mass tower, not a constant multiple
of the primitive series. In the massless limit, for $\Re s>1$,
it reduces to $E^{\rm full}_s(\tau)=2\zeta(2s)E_s(\tau)$.
M\"obius inversion can conversely recover the primitive family.

The connection with the $\SL(3)$ series is exact, and it involves the
spectral parameter $1-s$. Evaluating \eqref{MKEtower} at $x_2=x_3=0$
gives
\be\label{AB-Emin}
 E_{\rm osc}\big|_{x_2=x_3=0}
 =\frac{\pi^{2s-1}\Gamma(1-s)}{\Gamma(s)}\,y^{s/3}
 \sum_{n\ne0}\mathcal E^{\rm full}_{1-s,\,n^2y}(0;\tau):
\ee
the oscillatory series evaluated at $z=0$ is a tower of the
$q=1$ massive scalar sums at rescaled masses $n^2y$. The index $n$ is the
tower label of Section~\ref{sec:Jacobi}, not the dummy index in
\eqref{AB-q1-sum}. Here $1-s$ takes
the place of $(d+1)/2$; for $\Re s>3/2$ this is an identity of functions
rather than a physical dimension. The apparent poles at integers
$s\ge2$ are absent, as noted after \eqref{MKEtower}.
The same shift of order appears in the magnetic channel: by
Section~\ref{sec:pray}, the coefficient \eqref{pray-exact} at $p=\pm1$
is the Poincar\'e seed of $\mathcal E_{1-s,\mu}$.
For the three-torus problem $q=2$, the scalar
mass $M$ and the shape modulus $y$ are independent parameters.
A comparison with \eqref{EminDef} would require an actual Fourier
calculation or a Mellin transform in $M$. The massive scalar partition
function is a sum over the full momentum lattice $\Z^3$, and we do not
assume that it has the restricted three-channel support of the
degenerate Eisenstein series.

\subsection{The parabolic Kronecker limit formula}
\label{sec:KLF}
At the pole of the parent series the tower \eqref{MKEtower} becomes a
logarithmic
sum, and the finite part reproduces the classical Kronecker limit formula
for the ternary lattice zeta function. Its divisor arithmetic fixes the
normalization of the lattice formulas used in the torus comparisons.
At $s=3/2$ the lattice Eisenstein series has residue $2\pi$.
Let
\be\label{CRS-Akl}
 A_{p,r}=\sqrt{\frac{y}{\tau_2}}\,|p+r\tau|,
 \qquad
 \operatorname{FP}_{s=3/2}E^{\min}
 =\lim_{s\to3/2}\left(E^{\min}(g;s)-\frac{2\pi}{s-3/2}\right).
\ee
The constant term in \eqref{parabolic-expansion} expands as
\[
 \frac{2\pi\zeta(2s-2)}{s-1}y^{1-2s/3}
 =\frac{2\pi}{s-3/2}
       +4\pi\left(\gamma_E-1-\frac13\log y\right)+O(s-3/2).
\]
At this value of $s$, $C_s\mathcal K_{1-s}(X)=2\pi e^{-X}$.
Summing the signed orbits of the tower label before collecting divisors gives
\begin{align}\label{CRS-kronecker}
 \operatorname{FP}_{s=3/2}E^{\min}
 &=y^{1/2}E_{3/2}^{\rm full}(\tau)
       +4\pi\left(\gamma_E-1-\frac13\log y\right)\nonumber\\
 &\quad-2\pi\sum_{(p,r)\ne(0,0)}
       \log\left|1-\exp[-2\pi A_{p,r}
                          +2\pi i(p x_2+r x_3)]\right|^2 .
\end{align}
Equation \eqref{CRS-kronecker} is the case $n=3$ of the generalized
Kronecker first limit formula for lattice zeta functions
\cite{Terras1973,Efrat}, written in maximal-parabolic coordinates; see
also \cite[Eq.~(6)]{BumpGoldfeld} and
\cite[Theorem~1.1]{Agashe},\footnote{In \cite[Theorem~1.1]{Agashe} the
quantities $m^2$ and $d$ omit cross terms that are present when the
off-diagonal coordinate of the lower-rank lattice, here $\tau_1$, is
nonzero. With these terms restored, the case $n=3$ reproduces
\eqref{CRS-kronecker}, as we have checked numerically.} and
\cite[Appendix~A]{Kiritsis:1997em} for the same expansion in
string-theory notation. An arithmetic application of the general
formula, to zeta functions of totally real fields, is given in
\cite{LiuMasri}. The new point here is that its logarithmic sum
is the value at $s=3/2$ of the tower \eqref{MKEtower}. The
logarithmic sum is absolutely convergent for $y>0$, $\tau\in\HH$, and
real $x_2,x_3$.

The divisor arithmetic of the logarithmic sum is explicit. Let
$c[n,m]$ be the coefficient of $e^{2\pi i(nx_2+mx_3)}$ in the
oscillatory line of \eqref{CRS-kronecker}. For $(n,m)\ne(0,0)$,
\be\label{gcd-coefficient}
 c[n,m]=4\pi\,\sigma_{-1}(g)\,e^{-2\pi A_{n,m}},
 \qquad g=\gcd(|n|,|m|).
\ee
Indeed, expand
\[
 -\log|1-Q|^2=\sum_{d\ge1}\frac{Q^d+\bar Q^d}{d}.
\]
A contribution to $(n,m)$ requires
$(p,r)=(n/d,m/d)$ or $(-n/d,-m/d)$, hence $d\mid g$.
Homogeneity gives $d A_{n/d,m/d}=A_{n,m}$, and the two signs
supply the factor $4\pi$. In particular,
\be\label{divisor-integrality}
 \frac{g\,e^{2\pi A_{n,m}}}{4\pi}\,c[n,m]
       =g\sigma_{-1}(g)=\sigma_1(g)\in\Z_{>0}.
\ee
At $s=3/2$ one has $2\sigma_{2-2s}=2\sigma_{-1}$ and
$C_s\mathcal K_{1-s}(X)=2\pi e^{-X}$, so the coefficient of
$e^{2\pi i(nx_2+mx_3)}$ in \eqref{KroneckerEis} at the pole is again
\eqref{gcd-coefficient}. The logarithmic form and the Bessel expansion
therefore agree term by term at $s=3/2$, including the divisor weights of
nonprimitive and mixed-sign frequencies.

\subsection{Torus slicing and spin structures}
\label{sec:CRS}
To interpret the same lattice Eisenstein series on a physical three-torus, we
must specify how the parabolic coordinates describe its shape and how
spin labels enter. We first give the slicing dictionary, then identify
the invariant KK mass parameter. This prepares the shifted spectral
lattices used for the determinants in the next subsection.
The parabolic description singles out a two-torus with modulus $\tau$.
In the notation of a triangular three-torus slicing, put
\[
 Y=y^{-1/3},\qquad z=\xi_2+\xi_3\tau,\qquad
 \xi_2=x_3,\quad \xi_3=-x_2 .
\]
After the integral relabeling $(m_2,m_3)\mapsto(-m_2,-m_3)$,
the same series becomes
\be\label{CRS-epstein}
 E^{\min}(g;s)
 =\sum_{(m_1,m_2,m_3)\ne(0,0,0)}
 \left[\frac{Y}{\tau_2}|m_1+m_2\tau+m_3z|^2
                  +\frac{m_3^2}{Y^2}\right]^{-s}.
\ee
This is an equality of lattice quadratic forms. The gluing coordinates
$(\xi_2,\xi_3)$ refer to this slice convention and are related to the
matrix coordinates $(x_2,x_3)$ by the displayed dictionary.

In the three-torus partition functions of
Cappelli--Randellini--Sisti (CRS) \cite{Cappelli:2016xwp} (see also e.g.\ \cite{Hsieh:2015xaa}), a chosen
Euclidean time cycle and two-torus slice give the corresponding
parabolic data. Half-period evaluation at $(x_2,x_3)=(a/2,b/2)$
produces the Fourier phase $(-1)^{ap+br}$, with $a,b\in\{0,1\}$.
The four values form a finite vector under the Levi action:
by \eqref{elliptic-action}, $T$ sends $(a,b)$ to $(a,a+b)$ and $S$
exchanges $a,b$, modulo two. These labels transform like two binary
boundary-condition labels after a choice of origin for spin structures.
The three-torus has a third spin label, and its fermionic spectra
require shifts of the momentum lattice, as we now specify.

The physical mass interpretation is explicit for rectangular periods
$2\pi R_i$, where $i=0$ denotes Euclidean time. We take the chosen
Levi subgroup to act on cycles $(0,1)$, with cycle $2$ as spectator.
Volume normalization of the momentum quadratic form gives
\be\label{CRS-mass-dictionary}
 \tau_2=\frac{R_0}{R_1},\qquad
 \mu=\frac{R_0R_1}{R_2^2},\qquad
 m_N=\frac{R_1}{R_2}|N|,\qquad
 \mu_N=\tau_2m_N^2=N^2\mu,
 \quad N=n_2+\alpha_2 .
\ee
Here $\alpha_2=0,\frac12$ fixes the spectator boundary condition and
$m_N$ is the two-dimensional KK mass $|N|/R_2$ in units of $1/R_1$. The
Euclidean-time
cycle is the index $m_1$ of \eqref{CRS-epstein}, and exchanging the two
Levi cycles gives the $S$-image $\tau_2=R_1/R_0$ with the same $\mu$. This is the
mass combination in the CRS massive-theta product
\cite[Eqs.~(2.55)--(2.58)]{Cappelli:2016xwp}, and the combination that
is held fixed in the modular analysis of massive free fermions in
\cite{DowningMurthyWatts}. Under the modular
transformation $S$ of the selected two-torus,
$m_N\mapsto m_N|\tau|$ and $\tau_2\mapsto\tau_2/|\tau|^2$, so
$\mu_N$ is invariant. A change of slice involving the spectator cycle
instead reorganizes the full tower. The same Levi-invariant mass
therefore appears in both the primitive extraction and the physical
KK decomposition, although the two constructions perform different
arithmetic operations.

Equal spatial radii occur at $\mu=\tau_2$, hence at $\mu=1$ on the
slice $\tau=i$. In a sector periodic on both spatial cycles, the
quarter-turn $(j,N)\mapsto(N,-j)$ mixes the two-dimensional momentum $j$
with the KK species label $N$.
This is a finite geometric symmetry of the full tower.
The divisor weights and the
primitive selector above are independent of $\mu$.

\subsection{Spin-sector determinants from ordinary lattice Eisenstein series}
\label{sec:CRS-determinants}
\begin{figure}[!htbp]
\centering
\includegraphics[width=\linewidth]{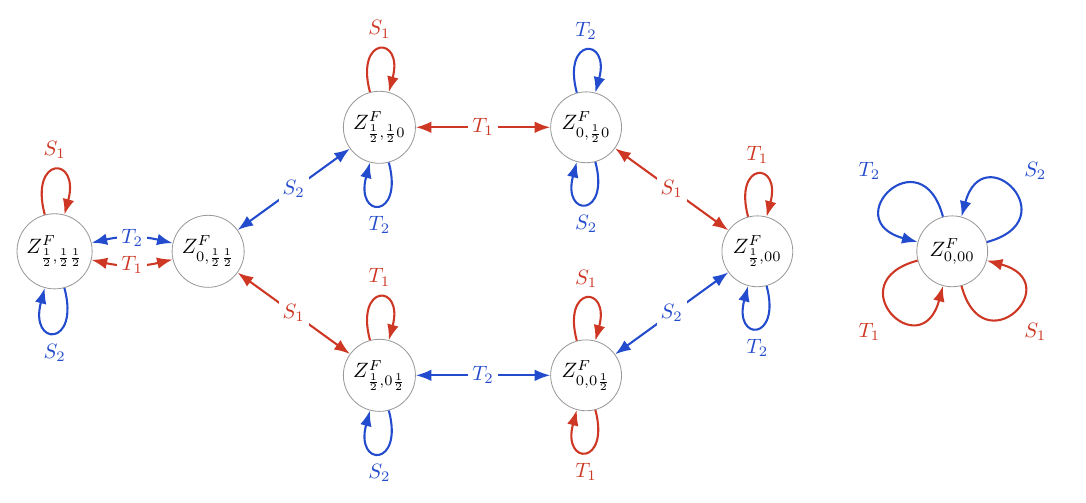}
\caption{Action on the eight spin sectors, redrawn from CRS
\cite[Figure~6]{Cappelli:2016xwp}. The generators act on the binary
labels $\epsilon=2\alpha$ as specified above. Red arrows denote
$T_1,S_1$, and blue arrows denote $T_2,S_2$. Loops indicate fixed
sectors. The periodic sector is isolated, while the seven nonzero
sectors form one orbit.}
\label{fig:CRS-spin}
\end{figure}

Spin boundary conditions shift the momentum lattice of the physical
torus. We now express these shifted sums through ordinary lattice Eisenstein
series on index-four sublattices. Differentiation in the spectral
parameter then gives all seven nonzero spin-sector determinant
magnitudes, including their normalization and product identity. Let the columns of $\Omega$ be the
three physical periods, choose a constant spin frame, and set
\be\label{CRS-shifted-zeta}
 Q=(2\pi)^2(\Omega^T\Omega)^{-1},\qquad
 Z_\alpha(Q;s)
 =\sum_{n\in\Z^3}'\big[(n+\alpha)^TQ(n+\alpha)\big]^{-s},
 \quad \alpha=\frac{\epsilon}{2},\quad\epsilon\in\{0,1\}^3 .
\ee
The prime removes a zero eigenvalue when present. An integral cycle
change $\Omega\mapsto\Omega M$, $M\in\SL(3,\Z)$, gives by reindexing
\be\label{CRS-spin-covariance}
 Z_\alpha(M^{-1}QM^{-T};s)=Z_{M^{-T}\alpha}(Q;s).
\ee
Reducing characteristics modulo integers recovers the CRS action on
the eight spin sectors. The zero characteristic is fixed and the seven
nonzero characteristics form one orbit. Figure~\ref{fig:CRS-spin} displays this action on the eight spin sectors. Under the Levi $\SL(2,\Z)$ alone
they split into orbits of sizes $1$, $3$ and $3$,
$\{(0,0,1)\}$, $\{(1,0,0),(0,1,0),(1,1,0)\}$ and
$\{(1,0,1),(0,1,1),(1,1,1)\}$. The Levi group fixes the spectator bit and
acts on the remaining two bits as on the half-periods of
Section~\ref{sec:CRS}, fixing $(0,0)$.

Let $\omega_0,\omega_1,\omega_2$ be the columns of $\Omega$, with
$\omega_0$ the Euclidean-time period. The CRS generators are
$T_i:\omega_0\mapsto\omega_0+\omega_i$ and
$S_i:(\omega_0,\omega_i)\mapsto(-\omega_i,\omega_0)$, for $i=1,2$.
With
$\epsilon=2\alpha=(a,b,c)$, the generators act as
\[
\begin{aligned}
 T_1:(a,b,c)&\mapsto(a+b,b,c),&
 S_1:(a,b,c)&\mapsto(b,a,c),\\
 T_2:(a,b,c)&\mapsto(a+c,b,c),&
 S_2:(a,b,c)&\mapsto(c,b,a),
\end{aligned}
\qquad\text{modulo }2.
\]

\begin{figure}[!htbp]
\centering
\begin{minipage}[b]{0.39\linewidth}\centering
\includegraphics[scale=0.9]{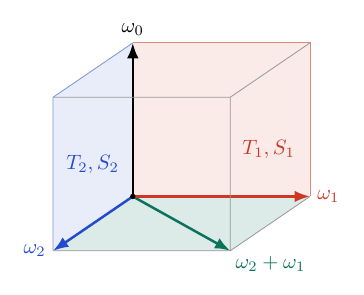}\\[2pt]
(a)
\end{minipage}\hfill
\begin{minipage}[b]{0.59\linewidth}\centering
\includegraphics[scale=0.9]{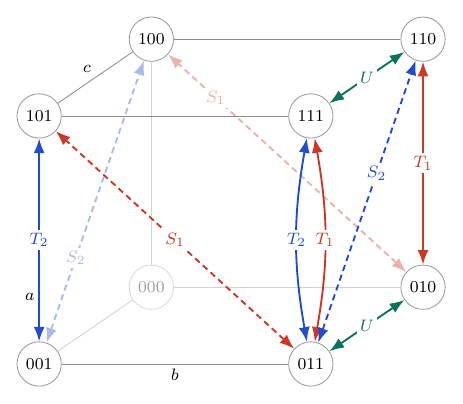}\\[2pt]
(b)
\end{minipage}
\caption{(a) Period cell of the space-time torus. The planes in which
$T_1,S_1$ (red) and $T_2,S_2$ (blue) act share the time period
$\omega_0$. The shear $U$ replaces $\omega_2$ by $\omega_2+\omega_1$ in
the spatial plane (green). (b) The eight spin sectors as the corners of
a cube, with labels $abc$ for
$\epsilon=2\alpha=(a,b,c)$. The cube is the
half-cell of the reciprocal lattice, and its corners are the eight
shifts of the momentum lattice. $a$ is drawn upward, $b$ to the right
and $c$ toward the viewer, as the periods in (a). The corner $000$ is
at the back, and the lines behind the three front faces are drawn
faint.
Solid arrows are $T_1$, $T_2$ and $U$, dashed arrows are $S_1$ and
$S_2$. A sector without an arrow of a given transformation is fixed by
it.}
\label{fig:CRS-spin-cube}
\end{figure}

The eight sectors are naturally arranged on a cube
(Figure~\ref{fig:CRS-spin-cube}, panel b). The fermionic momenta in
\eqref{CRS-shifted-zeta} are $n+\epsilon/2$. The cube is therefore
the half-cell of the reciprocal lattice, spanned by one half of each
of its basis vectors. Its corners are the eight possible shifts
$\epsilon/2$ of the momentum lattice, with $\epsilon=(a,b,c)$. Each $T_i$ moves a sector
along an edge parallel to the $a$ axis, and each $S_i$ along a face
diagonal. The arrows of $T_1,S_1$ stay in the faces of constant $c$,
and those of $T_2,S_2$ in the faces of constant $b$.

The two $\SL(2,\Z)$ subgroups share the time period $\omega_0$
(panel a), and together they generate transformations in the third
family of faces. For example, $U=S_2T_1S_2^{-1}$, that is $S_2^{-1}$
followed by $T_1$ and then $S_2$, is the shear
$\omega_2\mapsto\omega_2+\omega_1$ of the spatial torus. It acts as
$(a,b,c)\mapsto(a,b,c+b)$. Both $T_i$ give arrows parallel to $a$, and
their interplay with the $S_i$ gives arrows parallel to $c$. The two
subgroups overlap in the time period, and for this reason they do not
act independently: together they generate $\SL(3,\Z)$. Two $\SL(2,\Z)$
subgroups embedded block-diagonally in $\SL(4,\Z)$ would instead
commute.

The ``Corbino geometry'' of CRS \cite[Section~2.2]{Cappelli:2016xwp}
is a thickened torus whose inner and outer surfaces are two-tori. CRS
change the spatial labels by inserting half fluxes in this geometry
\cite[Section~2.3.2]{Cappelli:2016xwp}. We note that a cycle on the
inner surface can be moved through the bulk to the outer surface unless
there is a flux tube, that is a vortex, in between. In the absence of a
vortex, and for a given spin
structure of the bulk, the two boundary three-tori therefore carry the
same label $(a,b,c)$ and transform with the same matrix $M$, while
their shapes $Q$ differ.
Relative to the periodic sector the eight labels are the flat $\Z_2$
connections on the three-torus. They label a basis of ground states of
a $\Z_2$ gauge theory in one dimension higher, which $\SL(3,\Z)$
permutes as it permutes the labels (see \cite{WangWen} for the
representations of $\SL(3,\Z)$ in such theories), and the vortex is a
magnetic string of that theory.

Write $E(Q;s)=Z_0(Q;s)$. By homogeneity,
$E(cQ;s)=c^{-s}E(Q;s)$, and its determinant-one part is precisely the
degenerate $\SL(3)$ family \eqref{EminDef}. For $\epsilon\ne0$, the
lattice
$L_\epsilon=2\Z^3+\Z\epsilon=B_\epsilon\Z^3$ has index four;
we choose $\det B_\epsilon=4$. It consists of the zero and $\epsilon$
parity classes. Splitting its lattice sum into these two classes gives
\be\label{CRS-sublattice}
 Z_{\epsilon/2}(Q;s)
 =4^s E(B_\epsilon^TQB_\epsilon;s)-E(Q;s),\qquad\epsilon\ne0.
\ee
For example, $\epsilon=(1,0,0)$ admits
$B_\epsilon=\operatorname{diag}(1,2,2)$. The identity holds first for
$\Re s>3/2$ and then by meromorphic continuation. Thus the shifted
series is obtained from ordinary lattice Eisenstein series at different lattice
shapes, with their scales fixed by \eqref{CRS-sublattice}.

For a complex two-component Dirac fermion at vanishing gauge potential,
$D^\dagger D=(-\Delta_{T^3})\otimes I_2$, where $\Delta_{T^3}$ is the
physical scalar torus Laplacian. Its determinant magnitude is therefore
$|Z^F_\alpha(Q)|=\exp[-Z_\alpha'(Q;0)]$ for a nonzero characteristic.
This reproduces the Fock-space expression of CRS
\cite[Eqs.~(2.29)--(2.33) and (2.52)]{Cappelli:2016xwp}, including their
Casimir term. We checked this numerically for rectangular and for sheared
tori. CRS write the determinant as a Fock-space product and use Epstein
continuation only for its Casimir energy.
The two spinor components cancel the factor one-half in
$\log|\det D|=\frac12\log\det(D^\dagger D)$.
Since $E(Q;0)=-1$, differentiating \eqref{CRS-sublattice} yields
\be\label{CRS-dirac-magnitude}
 |Z^F_{\epsilon/2}(Q)|
 =4\exp\!\left[E_Q'(0)-E_{B_\epsilon^TQB_\epsilon}'(0)\right],
 \qquad \epsilon\ne0,
\ee
where $E_Q'(0)=\left.\partial_sE(Q;s)\right|_{s=0}$.
The factor 4 is fixed by analytic continuation. The same identity
gives $Z_{\epsilon/2}(Q;0)=0$, so these magnitudes are unchanged by a
common rescaling of $Q$.

The seven magnitudes vary with the torus shape, but they are not
independent, since their product is fixed. Indeed, the eight shifted
lattices partition $\frac12\Z^3$, hence
\[
 \sum_\epsilon Z_{\epsilon/2}(Q;s)=4^sE(Q;s).
\]
Subtracting the primed zero sector and differentiating at zero gives
\be\label{CRS-spin-product}
 \prod_{\epsilon\ne0}|Z^F_{\epsilon/2}(Q)|=4 .
\ee
Only the value $E(Q;0)=-1$ enters, so this relation holds for sheared
as well as rectangular tori. A change of shape can increase some
magnitudes only if the others compensate, since the logarithms of the
seven magnitudes sum to $\log4$. The relation also tests the overall
normalization, which would be invisible in ratios of sectors.

In fact the same argument applies to a flat torus of any dimension, where the
lattice zeta function again takes the value $-1$ at $s=0$. On a
two-torus with modulus $\tau$ the three nonzero characteristics give,
by Kronecker's second limit formula,
\[
 \exp\bigl[-Z_{\epsilon/2}'(Q;0)\bigr]
 =\left|\frac{\theta_i(\tau)}{\eta(\tau)}\right|^2,\qquad i=2,3,4,
\]
and the product formula becomes $|\theta_2\theta_3\theta_4|^2=4|\eta|^6$,
the modulus squared of the Jacobi identity
$\theta_2\theta_3\theta_4=2\eta^3$. Equation \eqref{CRS-spin-product}
is thus the three-torus analogue of the Jacobi identity.

The unprimed periodic partition function vanishes through its zero
modes. Equations
\eqref{CRS-dirac-magnitude}--\eqref{CRS-spin-product} determine
magnitudes. Determinant phases and the time-reversal anomaly require
additional data beyond this scalar spectrum.
In the seven sectors without zero modes, the partition functions
computed in \cite{Cappelli:2016xwp,Hsieh:2015xaa} at vanishing gauge
potential are real and positive, and $\SL(3,\Z)$ permutes them as in
\eqref{CRS-spin-covariance}, without phases
\cite[Eq.~(2.60) and Figure~6]{Cappelli:2016xwp},
\cite[Section~II]{Hsieh:2015xaa}. The anomalies discussed in these
references enter when the sectors are summed or projected.

Appendix~\ref{app:Green} develops the corresponding scalar Green
function and its relation to the lattice Eisenstein series.

\section{Conclusions and further directions}
\label{sec:principal}
The degenerate $\SL(3)$ lattice Eisenstein series realizes massive Jacobi
families of $\SL(2)$, with the additional Cartan coordinate as invariant
mass parameter, $\mu=y$. Its parabolic expansion is the exact tower
\eqref{MKEtower} of massive Kronecker--Eisenstein series. Primitive
elliptic projection
then extracts \eqref{MJ0} at every positive mass, with the normalization
\eqref{primitive-extraction}. Restoring the radial factor gives the
joint bulk eigenfunction \eqref{primitive-joint-Casimirs}.
The individual Heisenberg channels organize
the same expansion in a different way, and one of them supplies the
seed: the primitive massive Eisenstein series is the Poincar\'e series
of the abelian coefficient $\Psi_{1,0}$ (Section~\ref{sec:pray}). This
is the precise form in which the conjecture of \cite{MassiveThetaLifts}
holds.

For the three-torus application we use another arithmetic operation on
the same lattice Eisenstein family. Index-four parity sublattices express the seven
nonzero spin-sector Dirac determinant magnitudes as spectral derivatives
at zero. The primitive projection and the determinant construction share
the selected Levi subgroup and mass modulus, but impose different
conditions on lattice data. The extraction holds at every positive
invariant mass parameter. The determinant identity concerns a massless
three-dimensional Dirac field on an arbitrary flat torus; its
lower-dimensional masses arise from the spectator momentum. In this
case the shape-dependent determinants obey the exact constraint
$\prod_{\epsilon\ne0}|Z^F_{\epsilon/2}|=4$, the three-torus analogue of
the Jacobi identity $\theta_2\theta_3\theta_4=2\eta^3$.

There is also a separate spectral question, suggested by the mass
coordinate. At fixed
$\mu$ and $\tau$, the elliptic torus has the discrete spectrum
\eqref{elliptic-torus-geometry}. Allowing the radial coordinate $\mu$ to
vary gives a noncompact geometry with continuous fiber spectrum.
The coordinate $\mu$ is therefore not itself a spectral eigenvalue.
Moreover, the full Casimir equation couples the radial and $\tau$
dependence, so its Fourier coefficients need not be eigenfunctions of
the fiber operator alone. A global automorphic spectral decomposition
requires this coupling and the boundary behavior to be treated together.
We aim to return to the radial resolution and its physical applications in the future.

The degenerate family occupies only the one-dimensional locus
\[
 4c_2^3-27c_3^2+3c_2^2=0,\qquad
 c_2=\tfrac23s(2s-3),\qquad c_3=-\tfrac{2}{27}s(2s-3)(4s-3),
\]
of joint Casimir eigenvalues in the PP normalization, and it lacks the
maximal-unipotent coefficients with both simple-root charges nonzero
(Section~\ref{sec:pray}). These missing
channels motivate studying the generic two-parameter principal series.

Several other extensions remain. In the $q=2$ scalar problem
\eqref{AB-worldline}, the physical mass and $y$ should be kept
independent. A Mellin transform in the physical mass followed by the
parabolic expansion would determine the resulting higher-rank massive
objects. In the fermionic problem, determinant phases and anomalies
require data beyond the scalar lattice spectrum.
For a non-invertible symmetry the sectors of
Section~\ref{sec:CRS-determinants} are mixed linearly instead of
permuted, with coefficients built from associators, as worked out in
two dimensions in \cite{PerezLonaEtAl}, so that we expect the cube of
Figure~\ref{fig:CRS-spin-cube} to be replaced by a representation of
$\SL(3,\Z)$ that is in general not a permutation representation.

Nonzero Jacobi index requires a group that contains the Jacobi group
\cite{EichlerZagier,BerndtSchmidt}, with a central character preserved
by the Levi action. The Heisenberg group $N$ used here, the unipotent
radical of the Borel subgroup of $\SL(3)$, does not provide this, since
the Levi $\SL(2)$ mixes its sectors of fixed central charge
(Section~\ref{sec:H-coordinates}). A natural candidate is the
Fourier--Jacobi expansion of automorphic forms on $\mathrm{Sp}(4,\R)$,
the group denoted $\mathrm{Sp}_2(\R)$ in the outlook of
\cite{Berg:2019jhh}. There the unipotent radical of the Jacobi
parabolic subgroup is a Heisenberg group whose center commutes with the
Levi $\SL(2)$, so each central character defines a Jacobi index.

Finally, the limit $\mu\to0$ deserves a separate uniform analysis.
For $\Re s<1$, the members of \eqref{MKEtower} lie in the parameter
range of \cite[Corollary~3.5]{Berg:2019jhh}, and for $\Re s<0$ its
termwise argument gives their massless limits. Interchanging the $n$ sum
and the limit would require more care. The positive-mass primitive extraction likewise
does not by itself justify a Taylor expansion at zero mass.
Mellin methods should separate power terms, logarithms and singular
contributions. These questions are independent of the 
positive-mass identities established here.

\bigskip

\noindent {\bf Use of AI tools}.  We used Claude Code (Opus 5.5 and Fable 5.2) and GPT Codex (6.2 Sol and 6.2 Astra) to check calculations, write code, produce figures, edit the text and proofread the
final version. Everything was verified by the authors, who take full responsibility for the content.
\appendix
\section{Fourier expansions on the Heisenberg group}
\label{app:Heisenberg}
The Fourier coefficients used in Sections~\ref{sec:massive-content}
and~\ref{section:generalFourierexpansion} come from two expansions of
the same function: along the abelian radical $U_{2,1}$ and along the full
unipotent group $N$, a three-dimensional Heisenberg group. This appendix
derives both. We first derive, for an arbitrary function on
$N(\Z)\backslash N(\R)$, the expansion stated in
Section~\ref{sec:H-coordinates}, including the two polarizations of a
sector with nonzero central charge and the transform between them. We
then compute every coefficient of $E^{\min}$ by the two routes of
\cite[Appendix~B]{Pioline:2009qt}, in the notation of the main text.

\subsection{The Heisenberg group and its lattice}
\label{app:H-group}
Write $N(x)=N(x_1,x_2,x_3)$ for the unipotent factor in \eqref{gJac}.
The group law and the inverse are
\be\label{H-group-law}
 N(a,b,c)N(x_1,x_2,x_3)=N(x_1+a,x_2+b,x_3+c+ax_2),\qquad
 N(x)^{-1}=N(-x_1,-x_2,-x_3+x_1x_2).
\ee
The lattice $N(\Z)$ consists of the $N(a,b,c)$ with $a,b,c\in\Z$. It is
generated by $n_1=N(1,0,0)$ and $n_2=N(0,1,0)$, whose commutator
\be\label{H-commutator}
 n_1n_2n_1^{-1}n_2^{-1}=N(0,0,1)
\ee
generates its center. The center $Z=\{N(0,0,x_3)\}$ of $N$ is the
commutator subgroup $[N,N]$. Every subgroup of $N$ containing $Z$ is
normal, and every two-dimensional one is abelian. The two that are
stable under the diagonal torus are
\be\label{H-radicals}
 U_{2,1}=\{N(0,x_2,x_3)\},\qquad U_{1,2}=\{N(x_1,0,x_3)\},
\ee
the unipotent radicals of the two maximal parabolic subgroups
$P_{2,1}$ and $P_{1,2}$ of $\SL(3)$. Every unitary character of $N(\R)$ is
trivial on $[N,N]=Z$ and so factors through $N/Z\cong\R^2$. Triviality on
$N(\Z)$ then forces it to be $e^{2\pi i(px_2+qx_1)}$ with $(p,q)\in\Z^2$.
Characters of
$U_{2,1}$ or $U_{1,2}$, on the other hand, can be nontrivial on $Z$.
Following \cite{Pioline:2009qt}, we call the choice of one of these
abelian subgroups for a sector with nonzero central charge a
\emph{polarization}.

Let $f$ be a smooth function on $\SL(3,\R)$ with $f(\gamma g)=f(g)$ for
$\gamma\in N(\Z)$, and write $f(x)$ for $f(N(x)h)$ with the diagonal factor
$h$, that is $(y,\tau_2)$, held fixed. By \eqref{H-group-law} the
invariance reads
\be\label{H-invariance}
 f(x_1+a,x_2+b,x_3+c+ax_2)=f(x_1,x_2,x_3),\qquad a,b,c\in\Z ,
\ee
so $f$ is a function on the compact nilmanifold $N(\Z)\backslash N(\R)$.
The integral action \eqref{MatrixHeisenbergAction} of the main text is
\eqref{H-group-law} restricted to $N(\Z)$.

\subsection{Expansion along the center}
\label{app:H-center}
The center acts by integer translations of $x_3$. Expanding along it gives
\be\label{H-center-expansion}
 f=\sum_{k\in\Z}f_k,\qquad
 f_k(x)=\int_0^1 f(x_1,x_2,x_3+c)\,e^{2\pi ikc}\,dc
       =C_k(x_1,x_2)\,e^{-2\pi ikx_3},
\ee
with central character $e^{-2\pi ikx_3}$ as in
Section~\ref{section:generalFourierexpansion}. Since $Z$ is central, each
$f_k$ is again invariant under $N(\Z)$, and \eqref{H-invariance} becomes
\be\label{H-quasiperiodic}
 C_k(x_1+a,x_2+b)=e^{2\pi ikax_2}\,C_k(x_1,x_2),\qquad a,b\in\Z .
\ee
For $k=0$ the function $C_0$ is periodic in both variables, and
\be\label{H-abelian}
 f_0=\sum_{(p,q)\in\Z^2}\Psi_{p,q}\,e^{2\pi i(px_2+qx_1)},\qquad
 \Psi_{p,q}=\int_{[0,1]^3}f(x)\,e^{-2\pi i(px_2+qx_1)}\,d^3x .
\ee
Here $\Psi_{0,0}$ is the constant term along $N$, and the remaining
$\Psi_{p,q}$, functions of $y$ and $\tau_2$, are the abelian coefficients.
The electric channel and the magnetic channel of the main text are $\Psi_{0,q}$
and $\Psi_{p,0}$. For $k\ne0$, by contrast, \eqref{H-quasiperiodic} makes
$C_k$ periodic in $x_2$ but only quasi-periodic in $x_1$, so $f_k$ has no
expansion in characters of $N$.

\subsection{Nonzero central charge: two polarizations}
\label{app:H-polarizations}
Let $k\ne0$. Expanding the periodic function $C_k$ in $x_2$,
$C_k=\sum_pc_{k,p}(x_1)e^{2\pi ipx_2}$, condition \eqref{H-quasiperiodic}
with $(a,b)=(1,0)$ gives $c_{k,p}(x_1+1)=c_{k,p-k}(x_1)$. Hence
$c_{k,p}(x_1)$ depends on $x_1$ and $p$ only through $x_1-p/k$ and the
class of $p$ modulo $|k|$:
\be\label{H-parabolic-polarization}
 f_k=\sum_{\ell'=0}^{|k|-1}\ \sum_{p\in\ell'+|k|\Z}
 \widetilde W_{k,\ell'}\Bigl(x_1-\frac pk\Bigr)\,
 e^{2\pi i(px_2-kx_3)} .
\ee
Left translation by $N(0,b,c)\in U_{2,1}(\R)$ multiplies each term by
$e^{2\pi i(pb-kc)}$. This \emph{parabolic polarization} is therefore the
Fourier expansion along $U_{2,1}$: its phases are the characters of
\eqref{KroneckerEis} with $r=-k$, and each parabolic coefficient depends
on $x_1=\tau_1$ only through $\tau_1-p/k$.

Alternatively, $D_k=e^{-2\pi ikx_1x_2}C_k$ is periodic in $x_1$ and
satisfies $D_k(x_1,x_2+1)=e^{-2\pi ikx_1}D_k(x_1,x_2)$. Its Fourier
coefficients in $x_1$ therefore obey $d_{k,m}(x_2+1)=d_{k,m+k}(x_2)$.
Writing $m=-kn$ with $n\in|k|^{-1}\Z$, the coefficient depends on $x_2$
and $n$ only through $x_2-n$ within each class $n\in\Z+\ell/|k|$. This
gives the \emph{Schr\"odinger polarization}
\be\label{H-Schrodinger-polarization}
 f_k=\sum_{\ell=0}^{|k|-1}\ \sum_{n\in\Z+\ell/|k|}
 W_{k,\ell}(x_2-n)\,e^{2\pi ikx_1(x_2-n)}e^{-2\pi ikx_3},
 \qquad
 W_{k,\ell}(\xi)=\int_0^1 C_k\Bigl(x_1,\xi+\frac{\ell}{|k|}\Bigr)
 e^{-2\pi ikx_1\xi}\,dx_1 ,
\ee
which is the form \eqref{fixedk-NA} of the main text. Left translation by
$N(a,0,c)\in U_{1,2}(\R)$ multiplies each term by $e^{-2\pi ik(na+c)}$, so
this polarization is the Fourier expansion along $U_{1,2}$. For each of
the $|k|$ classes $\ell$, the function $W_{k,\ell}$ of one real variable
is a vector in the Schr\"odinger model of the representation of $N(\R)$
with central character $e^{-2\pi ikx_3}$, as in
\cite[Section~3.4]{Pioline:2009qt}.

Summing the sectors, \eqref{H-abelian} and
\eqref{H-Schrodinger-polarization} give the complete non-abelian Fourier
expansion of $f$,
\begin{align}\label{H-full-expansion}
 f&=\sum_{(p,q)\in\Z^2}\Psi_{p,q}\,e^{2\pi i(px_2+qx_1)}\nonumber\\
 &\quad+\sum_{k\in\Z\setminus\{0\}}\ \sum_{\ell=0}^{|k|-1}\
   \sum_{n\in\Z+\ell/|k|}W_{k,\ell}(x_2-n)\,
   e^{2\pi ikx_1(x_2-n)}\,e^{-2\pi ikx_3},
\end{align}
the analogue of \cite[Eq.~(3.36)]{Pioline:2009qt}; for $f=E^{\min}$ it
is \eqref{Heisenberg-expansion} of the main text. Replacing the second
line by \eqref{H-parabolic-polarization} gives the same function in the
parabolic polarization, the analogue of \cite[Eq.~(3.39)]{Pioline:2009qt}.

The two polarizations are related by a Fourier transform. Inserting
\eqref{H-parabolic-polarization} into the integral in
\eqref{H-Schrodinger-polarization}, grouping $p$ by its class and unfolding
the $x_1$ integral over $\R$ gives
\be\label{H-polarization-change}
 W_{k,\ell}(\xi)=\sum_{\ell'=0}^{|k|-1}e^{2\pi i\ell\ell'/|k|}\,
 \widehat{\widetilde W}_{k,\ell'}(k\xi),\qquad
 \widehat{F}(\omega)=\int_\R F(v)\,e^{-2\pi i\omega v}\,dv ,
\ee
with inverse
\[
 \widetilde W_{k,\ell'}(v)=\sum_{\ell=0}^{|k|-1}e^{-2\pi i\ell\ell'/|k|}
 \int_\R W_{k,\ell}(\xi)\,e^{2\pi ikv\xi}\,d\xi ,
\]
the analogue of \cite[Eq.~(3.40)]{Pioline:2009qt}. The class labels transform by
a finite Fourier transform of order $|k|$ and the continuous variables by
an ordinary Fourier transform. The abelian coefficients are not involved.

Invariant differential operators commute with left translations, so they
commute with the projections $f\mapsto f_k$ and
$f\mapsto\Psi_{p,q}e^{2\pi i(px_2+qx_1)}$. For $\Delta$ of \eqref{LB},
the Schr\"odinger polarization gives the reduced equation \eqref{NApde},
and the parabolic polarization gives
\be\label{H-parabolic-pde}
 \left[\frac32y^2\partial_y^2+\frac12\tau_2^2(\partial_v^2+\partial_{\tau_2}^2)
       -\frac{2\pi^2k^2y}{\tau_2}(v^2+\tau_2^2)\right]
 \widetilde W_{k,\ell'}=\lambda_s\widetilde W_{k,\ell'},\qquad
 v=x_1-\frac pk .
\ee
The Fourier transform \eqref{H-polarization-change} maps this equation to
\eqref{NApde}, as it maps $\partial_v$ and $v$ to multiplication by
$2\pi ik\xi$ and to $-(2\pi ik)^{-1}\partial_\xi$. The Levi $\SL(2,\Z)$
normalizes $U_{2,1}$ but not $N$, and by \eqref{mode-action} it does not
preserve the condition $r=-k$. A sector of fixed central charge is
therefore not Levi-stable in either polarization; the Levi-covariant
objects are the lattice sums of Section~\ref{sec:Jacobi}.

\subsection{The route along \texorpdfstring{$N$}{N}: Poisson summation in \texorpdfstring{$m_1$}{m1}}
\label{app:H-Emin}
After the relabeling $(m_2,m_3)\mapsto(-m_2,-m_3)$ used in
\eqref{CRS-epstein}, and with $z=x_3-x_2\tau$, the lattice sum
\eqref{EminDef} reads
\be\label{H-Emin-lattice}
 E^{\min}(g;s)=\sum_{m\in\Z^3\setminus\{0\}}
 \left[\frac{(m_1+c_m)^2+\tau_2^2(m_2-m_3x_2)^2}{y^{1/3}\tau_2}
       +y^{2/3}m_3^2\right]^{-s},\qquad
 c_m=m_3x_3+(m_2-m_3x_2)x_1 .
\ee
The route along $N$ uses the one-dimensional Fourier transform, for
$a,b>0$ and $\Re\sigma>\frac12$,
\be\label{H-Fourier-1d}
 \int_\R\frac{e^{-2\pi i\omega u}\,du}{(au^2+b)^{\sigma}}
 =\begin{cases}
 \dfrac{\sqrt\pi\,\Gamma(\sigma-\frac12)}{\Gamma(\sigma)}\,
   a^{-1/2}b^{\frac12-\sigma}, & \omega=0,\\[4mm]
 \dfrac{2\pi^\sigma}{\Gamma(\sigma)}\,a^{-1/2}
 \Bigl(\dfrac{|\omega|}{\sqrt{ab}}\Bigr)^{\sigma-\frac12}
 K_{\sigma-\frac12}\bigl(2\pi|\omega|\sqrt{b/a}\bigr), & \omega\ne0,
 \end{cases}
\ee
which follows from the proper-time integral \eqref{T-integral}. Following
\cite[Eqs.~(B.12)--(B.17)]{Pioline:2009qt}, we separate the terms with
$m_2=m_3=0$, which give $2\zeta(2s)y^{s/3}\tau_2^s$, and apply Poisson
summation in $m_1$ to the rest, with
\[
 a=\frac{1}{y^{1/3}\tau_2},\qquad
 b=y^{-1/3}\tau_2(m_2-m_3x_2)^2+y^{2/3}m_3^2,\qquad \sigma=s .
\]
The frequency $j\in\Z$ dual to $m_1$ comes with the phase $e^{2\pi ijc_m}$,
and the terms split into four groups.

The terms with $j=0$ and $m_3=0$ give
\[
 \frac{2\sqrt\pi\,\Gamma(s-\frac12)\,\zeta(2s-1)}{\Gamma(s)}\,
 y^{s/3}\tau_2^{1-s},
\]
which together with $2\zeta(2s)y^{s/3}\tau_2^s$ is the constant term of
$y^{s/3}E^{\rm full}_s(\tau)$, by \eqref{SL2fourier}.

The terms with $j=0$ and $m_3\ne0$ are
\be\label{H-route-N-zero}
 \frac{\sqrt\pi\,\Gamma(s-\frac12)}{\Gamma(s)}\,(y^{1/3}\tau_2)^{1/2}
 \sum_{m_3\ne0}\ \sum_{m_2\in\Z}
 \bigl[y^{-1/3}\tau_2(m_2-m_3x_2)^2+y^{2/3}m_3^2\bigr]^{\frac12-s}.
\ee
Poisson summation in $m_2$, with \eqref{H-Fourier-1d} at
$\sigma=s-\frac12$, gives the second constant term
$2\pi\zeta(2s-2)y^{\delta_s}/(s-1)$ of \eqref{parabolic-expansion} from the
zero frequency $j_2=0$. The frequencies $j_2\ne0$, with $p=-j_2m_3$ and the
signed divisors $m_3\mid p$, give the coefficients \eqref{pray-ordinary}
of the magnetic channel.

The terms with $j\ne0$ and $m_3=0$ have $q=jm_2\ne0$ and phase
$e^{2\pi iqx_1}$. Each pair $(j,m_2)$ contributes
\[
 \frac{2\pi^s}{\Gamma(s)}\,y^{s/3}\tau_2^{1/2}\,|j|^{2s-1}|q|^{\frac12-s}
 K_{s-\frac12}(2\pi|q|\tau_2).
\]
The signed divisors $j\mid q$ give the measure $\sigma^{\pm}_{2s-1}(q)$ and hence
the coefficient \eqref{Cdivisor} of the electric channel.

The terms with $j\ne0$ and $m_3\ne0$ carry nonzero central charge. Set
\be\label{H-route-N-labels}
 k=-jm_3,\qquad n=\frac{m_2}{m_3},\qquad
 R=\sqrt{(x_2-n)^2+y/\tau_2}.
\ee
The phase becomes
\[
 e^{2\pi ijc_m}=e^{2\pi ikx_1(x_2-n)}\,e^{-2\pi ikx_3},
\]
and each triple $(j,m_2,m_3)$ contributes
\be\label{H-route-N-term}
 \frac{2\pi^s}{\Gamma(s)}\,(y^{1/3}\tau_2)^s\,|j|^{2s-1}
 \bigl(|k|\tau_2R\bigr)^{\frac12-s}K_{s-\frac12}\bigl(2\pi|k|\tau_2R\bigr)\,
 e^{2\pi ikx_1(x_2-n)}e^{-2\pi ikx_3}.
\ee
For $n\in\Z+\ell/|k|$, a pair $(j,m_3)$ with $jm_3=-k$ admits an integer
$m_2=nm_3$ exactly when $j$ is a signed divisor of $\gcd(|k|,\ell)$. Summing
$|j|^{2s-1}$ over these divisors gives $\sigma^{\pm}_{2s-1}(k,\ell)$, and
\eqref{H-route-N-term} sums to the Schr\"odinger polarization
\eqref{fixedk-NA} with the wavefunctions \eqref{explicit-NA}.

Two remarks on the printed forms in \cite{Pioline:2009qt}. The prefactor in
\eqref{explicit-NA} is that of \cite[Eq.~(B.17)]{Pioline:2009qt} and the
divisor measure that of \cite[Eq.~(3.41)]{Pioline:2009qt}. As printed,
Eq.~(3.41) there omits the factor $(2\pi)^{s-1/2}$ carried by
\cite[Eqs.~(B.14), (B.17)]{Pioline:2009qt}, and Eq.~(B.17) sums over the
divisors of $|k|$ without the restriction to divisors of $\gcd(|k|,\ell)$
that gives $\sigma^{\pm}_{2s-1}(k,\ell)$; the
corresponding remark on Eq.~(B.11) follows
\eqref{H-Emin-parabolic-coefficient} below. The rescaled Bessel function of
\cite[Eq.~(3.31)]{Pioline:2009qt} is the function $\mathcal K$ of
\eqref{signed-divisors}, so these are not differences of normalization.

This exhausts the lattice sum. The constant term along $N$ consists of
the three constant terms found above, the abelian coefficients are
$\Psi_{0,q}$ and $\Psi_{p,0}$, and no coefficient $\Psi_{p,q}$ with
$pq\ne0$ occurs.

The reduced equations also give useful local comparisons. In the
electric channel, equation \eqref{qray-pde} admits the separated solutions
\[
 y^\alpha\sqrt{\tau_2}\,K_\nu(2\pi|q|\tau_2)
\]
provided that
\be\label{qray-indexlink}
 \nu^2-\frac14=2\lambda_s-3\alpha(\alpha-1).
\ee
At $\nu=s-1/2$ this gives $\alpha=s/3$ or $1-s/3$.
The exact lattice expansion selects $s/3$; the second local solution is
not an additional term in \eqref{qraymatch}.

For the magnetic channel, the small-$y$ behavior follows directly from its
Bessel function. For $\nu\notin\Z$, its small-argument expansion is
\be\label{Kexpand}
 K_\nu(X)=\frac{\Gamma(\nu)}{2}(X/2)^{-\nu}
      \left[1+\frac{(X/2)^2}{1-\nu}+O(X^4)\right]
 +\frac{\Gamma(-\nu)}{2}(X/2)^\nu
      \left[1+\frac{(X/2)^2}{1+\nu}+O(X^4)\right].
\ee
For fixed $\tau_2>0$, the powers in \eqref{pray-ordinary} therefore lie in
\be\label{prayexpand}
 \frac{s}{3}+\Z_{\ge0}
 \quad\hbox{and}\quad
 1-\frac{2s}{3}+\Z_{\ge0}.
\ee
The increments are integers. At integral Bessel
order the two-branch expression must be replaced by its limit,
which can contain logarithms. This small-$y$ expansion is different
from expanding the primitive massive modular family \eqref{MJ0}.

\subsection{The route along \texorpdfstring{$U_{2,1}$}{U(2,1)}: Poisson summation in \texorpdfstring{$(m_1,m_2)$}{(m1,m2)}}
\label{app:H-Emin-parabolic}
The second route, \cite[Eqs.~(B.2)--(B.8)]{Pioline:2009qt}, produces
the parabolic expansion \eqref{parabolic-expansion}; its regrouping by
central charge is \cite[Eqs.~(B.9)--(B.11)]{Pioline:2009qt}. The terms of
\eqref{H-Emin-lattice} with $m_3=0$ give $y^{s/3}E^{\rm full}_s(\tau)$. For
$m_3\ne0$ we apply Poisson summation over $(m_1,m_2)\in\Z^2$, using the
two-dimensional analogue of \eqref{H-Fourier-1d}: for a positive
definite $2\times2$ matrix $A$, $b>0$ and $\Re\sigma>1$,
\[
 \int_{\R^2}\frac{e^{-2\pi i\,\omega\cdot w}\,d^2w}{(w^{T}Aw+b)^{\sigma}}
 =\begin{cases}
 \dfrac{\pi}{(\sigma-1)\sqrt{\det A}}\,b^{1-\sigma}, & \omega=0,\\[4mm]
 \dfrac{2\pi^\sigma}{\Gamma(\sigma)\sqrt{\det A}}
 \Bigl(\dfrac{\omega^{T}A^{-1}\omega}{b}\Bigr)^{\frac{\sigma-1}{2}}
 K_{\sigma-1}\bigl(2\pi\sqrt{b\,\omega^{T}A^{-1}\omega}\bigr), & \omega\ne0 ,
 \end{cases}
\]
by the proper-time integral \eqref{T-integral} and a Gaussian integral.
The summand of \eqref{H-Emin-lattice} is $(w^TAw+b)^{-s}$ with
\[
 w=(m_1,m_2)+m_3(x_3,-x_2),\qquad
 A=\frac{1}{y^{1/3}\tau_2}\begin{pmatrix}1&\tau_1\\ \tau_1&|\tau|^2\end{pmatrix},
 \qquad \det A=y^{-2/3},\qquad b=y^{2/3}m_3^2 .
\]
The shift produces the phase $e^{2\pi im_3(n_1x_3-n_2x_2)}$ for the dual
frequency $\omega=(n_1,n_2)$, and the quadratic form in the Bessel
argument is
\[
 \omega^TA^{-1}\omega=y^{1/3}u,\qquad u=\frac{|n_2-n_1\tau|^2}{\tau_2}.
\]
The result is
\begin{align}\label{H-route-parabolic}
 \sum_{(m_1,m_2)\in\Z^2}[\cdots]^{-s}
 &=\frac{\pi\,y^{\delta_s}|m_3|^{2-2s}}{s-1}\nonumber\\
 &\quad+\frac{2\pi^s}{\Gamma(s)}\,y^{\frac12-\frac s6}|m_3|^{1-s}
 \sum_{(n_1,n_2)\ne(0,0)}u^{\frac{s-1}2}
 K_{1-s}\bigl(2\pi|m_3|\sqrt{yu}\bigr)\,e^{2\pi im_3(n_1x_3-n_2x_2)} .
\end{align}
Summing the first term over $m_3\ne0$ gives the second constant term of
\eqref{parabolic-expansion}. In the second term put
$(p,r)=m_3(-n_2,n_1)$. Then $u=u_{\boldsymbol r}/m_3^2$, the phase is
$e^{2\pi i(px_2+rx_3)}$, and the signed divisors $m_3$ of $\gcd(|p|,|r|)$
produce the measure $2\sigma_{2-2s}$. This gives \eqref{KroneckerEis}.

Its $r=0$ terms are again the magnetic channel. The terms with $r=-k\ne0$ form
the parabolic polarization \eqref{H-parabolic-polarization}. Since
$|p-k\tau|^2=k^2((\tau_1-p/k)^2+\tau_2^2)$, and $\gcd(|p|,|k|)$ depends only
on the class $\ell'$ of $p$ modulo $|k|$, the coefficient is
\be\label{H-Emin-parabolic-coefficient}
 \widetilde W_{k,\ell'}(v)=C_s\,y^{\delta_s}\sigma^{\pm}_{2-2s}(k,\ell')\,
 \mathcal K_{1-s}\Bigl(2\pi|k|\sqrt{y/\tau_2}\,\sqrt{v^2+\tau_2^2}\Bigr).
\ee
As printed, \cite[Eq.~(B.11)]{Pioline:2009qt} sums over the divisors of
$|k|$, without the restriction to divisors of $\gcd(|k|,\ell')$ that the
integer labels \cite[Eq.~(B.10)]{Pioline:2009qt} require; the measure
demanded by \eqref{KroneckerEis} is
$\sigma^{\pm}_{2-2s}(k,\ell')=2\sigma_{2-2s}(\gcd(|k|,\ell'))$, over signed
divisors.

The change of polarization \eqref{H-polarization-change} recovers the
Schr\"odinger form. The Fourier transform in $v$ is, for $a,b>0$,
\be\label{H-Fourier-Bessel}
 \int_\R\mathcal K_\nu\bigl(b\sqrt{v^2+a^2}\bigr)e^{-2\pi i\omega v}\,dv
 =\sqrt{2\pi}\,b^{-2\nu}a^{1-2\nu}\,
 \mathcal K_{\frac12-\nu}\bigl(a\sqrt{b^2+4\pi^2\omega^2}\bigr),
\ee
and the finite Fourier transform of the divisor measure is
\be\label{H-divisor-transform}
 \sum_{\ell'=0}^{|k|-1}e^{2\pi i\ell\ell'/|k|}\,\sigma^{\pm}_{2-2s}(k,\ell')
 =|k|^{2-2s}\,\sigma^{\pm}_{2s-1}(k,\ell).
\ee
The last identity follows from
\[
 \sigma_{2-2s}(\gcd(\ell',|k|))=\sum_{d\mid\gcd(\ell',|k|)}d^{2-2s}
\]
by summing the geometric series over $\ell'$. Inserting
\eqref{H-Emin-parabolic-coefficient}--\eqref{H-divisor-transform} into
\eqref{H-polarization-change}, with
\[
 \nu=1-s,\qquad a=\tau_2,\qquad b=2\pi|k|\sqrt{y/\tau_2},\qquad \omega=k\xi ,
\]
gives exactly
\eqref{explicit-NA}. The two routes therefore agree. The parabolic route
makes the Levi action and the massive tower of Section~\ref{sec:Jacobi}
manifest. The route along $N$ makes the central characters of
Section~\ref{section:generalFourierexpansion} manifest.

\section{The cubic Casimir boundary coefficient}
\label{app:C3}
The construction in Section~\ref{sec:Jacobi} verifies the cubic
condition of \eqref{MJdefinition} directly on the lattice sums. This appendix explains why
that verification is needed: the relevant boundary coefficient of the
$\SL(3)$ cubic Casimir does not coincide with the Jacobi cubic operator
\eqref{Jacobi-cubic}.
We record the coordinate conversion and the operator comparison to
make the distinction explicit.
This appendix uses the PP chart
$(\nu,u,t,c_0,\psi)$, with
\[
 T=u+it=\tau_{\rm PP},\qquad
 Z=\psi+Tc_0=z_{\rm PP},\qquad
 (\nu,T,Z)=(y^{-1},-\bar\tau,-\bar z).
\]
These variables are distinct from the matrix coordinates of the main text.
In real coordinates all coefficients below are placed to the left
of derivatives. Define
\[
 D=\partial_{c_0}-u\partial_\psi,\qquad
 \mathcal L=t^2(\partial_u^2+\partial_t^2),\qquad
 \mathcal B=\frac{1}{t}D^2+t\partial_\psi^2 .
\]
The cubic operator obtained from the PP Casimir
\cite[Eq.~(A.13)]{Pioline:2009qt}, realized by the Killing vectors
\cite[Eq.~(2.4)]{Pioline:2009qt}, is conveniently written as follows.\footnote{We use
$F_p=\psi\partial_{c_0}+2ut\partial_t+(u^2-t^2)\partial_u$,
with the sign consistent with the matrix basis in PP, Eq.~(2.2).
This is opposite to the printed sign of $F_p$ in Eq.~(2.4).
With this correction, Eq.~(A.13) gives \eqref{C3full}.}
\be\label{C3full}
 C_3=\mathcal L+2\nu\mathcal L\partial_\nu
       -\mathcal B\partial_\nu
       -2\nu^3\partial_\nu^3-9\nu^2\partial_\nu^2-6\nu\partial_\nu
       +\frac{1}{\nu}C_3^{\rm bd},
\ee
where
\be\label{C3bd-real}
 C_3^{\rm bd}
 =-\mathcal B+(D^2-t^2\partial_\psi^2)\partial_t
                 +2tD\partial_\psi\partial_u .
\ee

The term \emph{boundary coefficient} means the following precise
operation: on a $\nu$-independent function $F$,
\[
 C_3F=\mathcal LF+\nu^{-1}C_3^{\rm bd}F .
\]
Thus $C_3^{\rm bd}$ is the coefficient of $\nu^{-1}$, one part of the
restriction of $C_3$ to $\nu$-independent functions.
Equivalently, $\nu\,C_3F\to C_3^{\rm bd}F$ as $\nu\to0$. Since $\nu=\mu^{-1}$,
this rescaled limit is a large-mass limit,
rather than the massless limit $\mu\to0$.

The inverse coordinate change is
$c_0=(Z-\bar Z)/(T-\bar T)$ and
$\psi=(T\bar Z-\bar T Z)/(T-\bar T)$.
Applying the chain rule to \eqref{C3bd-real} gives
\begin{align}\label{C3bd-complex}
 C_3^{\rm bd}=-i(T-\bar T)\bigl[
  &2\partial_Z\partial_{\bar Z}
  +(T-\bar T)(\partial_{\bar T}\partial_Z^2
                         -\partial_T\partial_{\bar Z}^2)\nonumber\\
  &+(Z-\bar Z)(\partial_Z^2\partial_{\bar Z}
                         -\partial_Z\partial_{\bar Z}^2)\bigr].
\end{align}
Now put
\[
 A=-4t^2\partial_{\bar T}\partial_Z^2
           -4t\,\Im Z\,\partial_Z^2\partial_{\bar Z},\qquad
 \bar A=-4t^2\partial_T\partial_{\bar Z}^2
           -4t\,\Im Z\,\partial_Z\partial_{\bar Z}^2 .
\]
The actual comparison is
\be\label{cubic-comparison}
 C_3^{\rm bd}=2\Delta^{\rm Jac}_{Z,0,0}-i(A-\bar A),
 \qquad C_{0,0}=A+\bar A .
\ee
Here $C_{0,0}$ denotes the operator \eqref{Jacobi-cubic} with
$(\tau,z)$ renamed $(T,Z)$. Under the antiholomorphic coordinate change
$(T,Z)=(-\bar\tau,-\bar z)$, direct substitution gives an overall minus
sign. Neither choice affects the comparison below. The coefficients of
$\partial_{\bar T}\partial_Z^2$ and
$\partial_T\partial_{\bar Z}^2$ already show that no constants $a,b$
can give $C_3^{\rm bd}=aC_{0,0}+b\Delta^{\rm Jac}_{Z,0,0}$, and no
functions $a,b$ either: the two coefficients have ratio $-1$ in
$C_3^{\rm bd}$ and $+1$ in $C_{0,0}$.

Equation~\eqref{cubic-comparison} expresses the Jacobi cubic operator
through the
sum $A+\bar A$, and the boundary coefficient of the $\SL(3)$ cubic
through the difference $A-\bar A$ together with the quadratic term
$2\Delta^{\rm Jac}_{Z,0,0}$. One could therefore seek a
transformation $\mathcal T$ that leaves $A$ fixed and sends $\bar A$
to $-\bar A$. Since a real coordinate change preserves complex
conjugation, such a transformation would require a more general
intertwining operator, which we do not pursue here. For our lattice
sums, the Jacobi cubic equation follows directly from the radial-profile
identity in Section~\ref{sec:Jacobi}.

\section{Torus geometry and the normalized Green function}
\label{app:Green}
The lattice geometry used in Section~\ref{sec:CRS-determinants} also
determines a Green function on the physical three-torus. We explain
how spatial rotations and changes of lattice basis enter this geometry,
then relate the Green function to the lattice Eisenstein family by the classical
phase--shift reflection formula. This abelian momentum expansion is
distinct from the Heisenberg expansion of
Section~\ref{section:generalFourierexpansion}.

\subsection{Period lattices and torus shapes}
Let the columns of an oriented matrix $\Omega$ be the physical periods
of $\R^3/\Omega\Z^3$. In unit-period coordinates $x\in\R^3/\Z^3$,
a point has Euclidean representative $\Omega x$, and
\[
 H=\Omega^T\Omega,\qquad ds^2=dx^THdx,\qquad
 V=\det\Omega=\sqrt{\det H}>0.
\]
A spatial rotation $R\in\SO(3)$ sends $\Omega$ to $R\Omega$ and leaves
$H$ unchanged. Removing the volume gives
\[
 g=V^{-1/3}\Omega^T\in\SL(3,\R),\qquad
 h=V^{-2/3}H=gg^T.
\]
Rotations act by $g\mapsto gR^T$, so the unit-volume marked metrics
form $\SL(3,\R)/\SO(3)$, the symmetric space of \eqref{EminDef}.
An integral basis change $\Omega\mapsto\Omega M$, $M\in\SL(3,\Z)$,
describes the same lattice and acts as
\[
 H\mapsto M^THM,\qquad x\mapsto M^{-1}x,\qquad g\mapsto M^Tg.
\]
The oriented unit-volume torus shapes therefore form
$\SL(3,\Z)\backslash\SL(3,\R)/\SO(3)$.
The rotation quotient removes the choice of Euclidean frame; the
integral quotient removes the choice of lattice basis. Rotations
preserving a fixed lattice form its finite proper point group, given
by $M^THM=H$ with $M\in\SL(3,\Z)$. For the cubic torus these are
the 24 orientation-preserving signed permutations of the axes.

\subsection{The Green function and phase--shift reflection}
With $\Delta_H=(H^{-1})^{ij}\partial_i\partial_j$, the zero-mean Green
function of $-\Delta_H$ is
\be\label{Green}
 G_H(x)=\frac{1}{4\pi^2V}
 \sum_{n\in\Z^3\setminus\{0\}}
       \frac{e^{2\pi i n\cdot x}}{n^TH^{-1}n},
\ee
understood distributionally, or by inserting
$e^{-4\pi^2\varepsilon n^TH^{-1}n}$ and taking
$\varepsilon\to0^+$. It satisfies
\be\label{Green-PDE}
 -\Delta_HG_H=\delta_H-\frac1V,\qquad
 \int_{\R^3/\Z^3}G_H\,d{\rm vol}_H=0 ,
\ee
where $\delta_H$ has unit integral with respect to
$d{\rm vol}_H=V\,d^3x$. The subtraction is required because the
Laplacian annihilates constants. Since $4\pi^2n^TH^{-1}n=n^TQn$,
this is the same physical-torus spectrum as in
\eqref{CRS-shifted-zeta}. Near the source,
$G_H(x)\sim(4\pi\sqrt{x^THx})^{-1}$; the periodic correction
depends on the whole lattice.

To make the relation to the Eisenstein series explicit, introduce
the phase and shift specializations of a \emph{Kronecker--Eisenstein
family}:
\begin{align}
 \mathcal P_H(s;x)&=\sum_{n\ne0}
 \frac{e^{2\pi i n\cdot x}}{(n^TH^{-1}n)^s},\label{Green-phase}\\
 \mathcal Z_H(t;x)&=\sum_{m\in\Z^3}
 [(m+x)^TH(m+x)]^{-t},\qquad x\notin\Z^3.
 \label{Green-shift}
\end{align}
Both sums converge absolutely when the real part of their spectral
parameter exceeds $3/2$. Poisson summation gives the theta identity
\[
 \sum_{n\in\Z^3}e^{-\pi u n^TH^{-1}n+2\pi i n\cdot x}
 =Vu^{-3/2}\sum_{m\in\Z^3}e^{-\pi(m+x)^TH(m+x)/u},\qquad u>0.
\]
Splitting the Mellin integrals at $u=1$ and retaining the Fourier
zero-mode subtraction yields
\be\label{Green-reflection}
 \pi^{-s}\Gamma(s)\mathcal P_H(s;x)
 =V\pi^{-(3/2-s)}\Gamma(3/2-s)\mathcal Z_H(3/2-s;x).
\ee
This is Siegel's functional equation for lattice sums with real
characteristics \cite[Chapter~I, \S5, Theorem~3, Eq.~(61)]{SiegelTata},
also reproduced in \cite[Appendix~E.3, Eqs.~(224)--(225)]{BHKS14}.
It holds by analytic continuation for arbitrary real $x$ off the
lattice, including irrational separations.\footnote{In Siegel's notation,
take $n=3$, $P=1$, $Q=H^{-1}$, $u=x$ and $v=0$. The determinant factor
is $V$; reindexing changes the reflected shift $-x$ to $+x$.
The two-dimensional version in \cite[Appendix~E.2]{BHKS14} reflects
$s$ to $1-s$.}
At $s=1$ the prefactors in \eqref{Green-reflection} give
\be\label{Green-Coulomb}
 G_H(x)=\frac{1}{4\pi}\mathcal Z_H(\tfrac12;x),\qquad x\notin\Z^3.
\ee
The right side is an analytically continued Coulomb lattice sum.
The unregularized sum diverges; continuation retains precisely the
zero mean and neutralizing constant in \eqref{Green-PDE}.

For $h=gg^T$, the zero-characteristic value
$\mathcal P_h(s;0)=E^{\min}(g;s)$ is exactly \eqref{EminDef}.
The physical separation $x$ is an additional argument, distinct from
the Iwasawa coordinates and the elliptic variable $z=x_3-x_2\tau$
in the main text. A general shift $m+x$ cannot be absorbed into a
change of the homogeneous quadratic form. At the source the Green
function is singular; continuation of the zero-characteristic series
gives a regularized quantity, not its ordinary coincident-point value.
Finally, reindexing $n\mapsto M^Tn$ gives the covariance
\be\label{Green-covariance}
 G_{M^THM}(M^{-1}x)=G_H(x),\qquad M\in\SL(3,\Z).
\ee
Thus the period-lattice description relates the shape space of the
Eisenstein series to the normalized physical Green function.

\end{document}